\documentclass[aps,twocolumn,prl,superscriptaddress,nobibnotes]{revtex4-2}
\usepackage[mathlines]{lineno}

\usepackage{amsmath,amssymb}
\usepackage{graphicx,xcolor,booktabs,siunitx}
\usepackage{tikz}
\usepackage{iftex}
\ifPDFTeX
  \usepackage{CJKutf8}
  
\else
  \usepackage{xeCJK}
  
\fi
\usepackage{pgfplots}
\pgfplotsset{compat=1.16}
\usetikzlibrary{arrows.meta,patterns,decorations.pathreplacing}
\definecolor{sicol}{RGB}{120,160,220}
\definecolor{defcol}{RGB}{213,94,0}
\definecolor{portcol}{RGB}{20,120,90}
\usepackage{bm,float}
\usepackage[colorlinks=true,linkcolor=blue,citecolor=blue,urlcolor=blue]{hyperref}

\newcommand{\ket}[1]{\left|#1\right\rangle}
\newcommand{\dx}{\mathrm{d}}
\usepackage{etoolbox}
\usepackage{bibunits}
\hypersetup{hypertexnames=false}
\defaultbibliographystyle{apsrev4-2}
\makeatletter

\AtBeginDocument{\global\let\auto@bib\@empty
  \global\let\write@bibliographystyle\relax}
\newcommand{\HEBBibScope}[1]{%
  \def\@extra@b@citeb{.#1}%
  \def\@extra@binfo{.#1}%
  \let\auto@bib@innerbib\@empty
}
\newcommand{\HEBSupplementSetup}{%
  \frontmatter@init
  \let\set@footnotewidth\set@footnotewidth@one
  \let\compose@footnotes\compose@footnotes@one
  \let\columngrid@setup\onecolumn@grid@setup
  \onecolumn@grid@setup
  \patchcmd{\frontmatter@footnotemark}{frontmatter.}{supp.frontmatter.}{}{}
  \patchcmd{\frontmatter@makefntext}{frontmatter.}{supp.frontmatter.}{}{}
  \patchcmd{\present@bibnote}{frontmatter.}{supp.frontmatter.}{}{}
  \global\setbox\absbox\box\voidb@x
  
  \def\title@column##1{\minipagefootnote@init##1\minipagefootnote@foot}%
  \let\close@column\relax
  \let\HEBOriginalLabel\label
  \def\label##1{\def\HEBLabel{##1}\def\HEBFirst{FirstPage}%
    \def\HEBLast{LastBibItem}%
    \ifx\HEBLabel\HEBFirst\HEBOriginalLabel{SupplementFirstPage}%
    \else\ifx\HEBLabel\HEBLast\HEBOriginalLabel{SupplementLastBibItem}%
    \else\HEBOriginalLabel{##1}\fi\fi}%
}
\makeatother

\begin{document}

\begin{bibunit}[apsrev4-2]
\HEBBibScope{main}

\title{Crucial Role of Hyperfine Resolution in Electronic Bridge Excitation of the $^{229}$Th Nucleus}

\author{Yan Zhang (张彦)}
\email[These authors contributed equally to this work.]{ }
\affiliation{\it Key Laboratory of Atomic and Molecular Physics $\&$ Functional Materials of Gansu Province, College of Physics and Electronic Engineering, Northwest Normal University, Lanzhou 730070, China}

\author{Dongni Chen (陈冬妮)}
\email[These authors contributed equally to this work.]{ }
\affiliation{\it Research Center for Advanced Optics and Photoelectronics, Department of Physics, College of Science, Shantou University, Shantou 515063, China}

\author{Wu Wang (王武)}
\email[Corresponding author: ]{wangwu@itp.ac.cn}
\affiliation {\it Institute of Theoretical Physics, Chinese Academy of Sciences, Beijing 100190, China}

\author{Shan-Gui Zhou (周善贵)}
\email[Corresponding author: ]{sgzhou@itp.ac.cn}
\affiliation {\it Institute of Theoretical Physics, Chinese Academy of Sciences, Beijing 100190, China}
\affiliation {\it School of Physical Sciences, University of Chinese Academy of Sciences, Beijing 100049, China}
\affiliation {\it School of Nuclear Science and Technology, University of Chinese Academy of Sciences, Beijing 100049, China}

\date{\today}

\begin{abstract}
Electronic bridge (EB) excitation is a promising approach to driving the nuclear clock transition in trapped $^{229}\mathrm{Th}$ ions. However, the achievable efficiency of conventional hyperfine-unresolved EB schemes remains unclear. By developing a quantum-optical four-level model that incorporates finite laser linewidths and electronic decay, we derive two complementary analytical upper bounds on the isomeric population, bypassing the difficulty of obtaining a general dynamical solution. These bounds reveal fundamental limitations of conventional EB schemes, regardless of driving-field profiles. For typical EB parameters, the isomeric populations in $^{229}\mathrm{Th}^{2+}$ and $^{229}\mathrm{Th}^{3+}$ cannot exceed $4.4\times10^{-2}$ and $4.2\times10^{-4}$, respectively. In the rate-equation regime, the upper limit is $1/3$ even without electronic decay, as in $^{229}\mathrm{Th}^{35+}$. To overcome these limits, we investigate hyperfine electronic bridge (HEB) schemes. Despite vanishing steady-state isomeric populations, stimulated Raman adiabatic passage enables populations exceeding $90\%$ in $^{229}\mathrm{Th}^{2+}$ and $^{229}\mathrm{Th}^{3+}$ at laser linewidths of $1~\mathrm{kHz}$ and $1~\mathrm{Hz}$, respectively. Our findings highlight the importance of hyperfine resolution and quantum control for efficient nuclear excitation and guide future EB verification and HEB-based experiments.
\end{abstract}
\maketitle

% ===========================================================================

\textit{Introduction---}The exceptionally low-energy nuclear isomer in $^{229}\mathrm{Th}$, with an excitation energy of about 8~eV, offers a unique opportunity for developing nuclear clocks \cite{Peik2003} and testing fundamental physics \cite{Flambaum2006,Fadeev2020,Beeks2021,Thirolf2024,Yu2024,Fuchs2025,Caputo2025,Beeks2025,Lu2026,Ma2026,Derevianko2026}. Two main experimental platforms are being explored: solid-state systems and trapped ions. Benefiting from large ensembles of thorium nuclei, solid-state systems have achieved direct nuclear excitation \cite{Tiedau2024,Elwell2024,Zhang2024,Elwell2025,Morawetz2026} and feedback-stabilized nuclear clock operation \cite{ToscaniDeCol2026,Huang2026,Wang2026}. In contrast, trapped ions offer excellent control over systematic frequency shifts \cite{Campbell2012,Yu2024,Yamaguchi2024,Flambaum2025,Zitzer2025,Maurya2026,Derevianko2026}, but direct nuclear excitation remains experimentally challenging due to the limited number of trapped ions \cite{Campbell2011,Zitzer2024,Moritz2025,Li2025Trap,Shigekawa2026}. Therefore, efficient nuclear excitation is crucial for the trapped-ion platform \cite{Wang2026_3+,Si2025}.

The electronic bridge (EB) mechanism, formulated as a third-order process in quantum electrodynamics \cite{Tkalya1992,Matinyan1998}, is considered a promising approach for efficient nuclear excitation in $^{229}\mathrm{Th}$. In this process, the nuclear transition is driven by a laser field through electronic transitions mediated by the nucleus-electron interaction, as illustrated in Fig.~\ref{fig:EB_models}. In particular, two-photon EB excitation employs two lasers with wavelengths longer than 148 nm \cite{Campbell2009,Porsev2010,Muller2017,Borisyuk2019,Bilous2020,Cai2021,Porsev2021,Dzyublik2022,Li2023,Dzuba2025a,Dzuba2025,Kirschbaum2026}, thereby circumventing the challenges of high-power 148-nm laser generation \cite{Lal2025,Xiao2026,Li2026}.
Despite decades of theoretical investigations, EB excitation of $^{229}\mathrm{Th}$ has not yet been experimentally demonstrated.

\begin{figure}[t!]
    \centering
    \includegraphics[width=0.92\columnwidth]{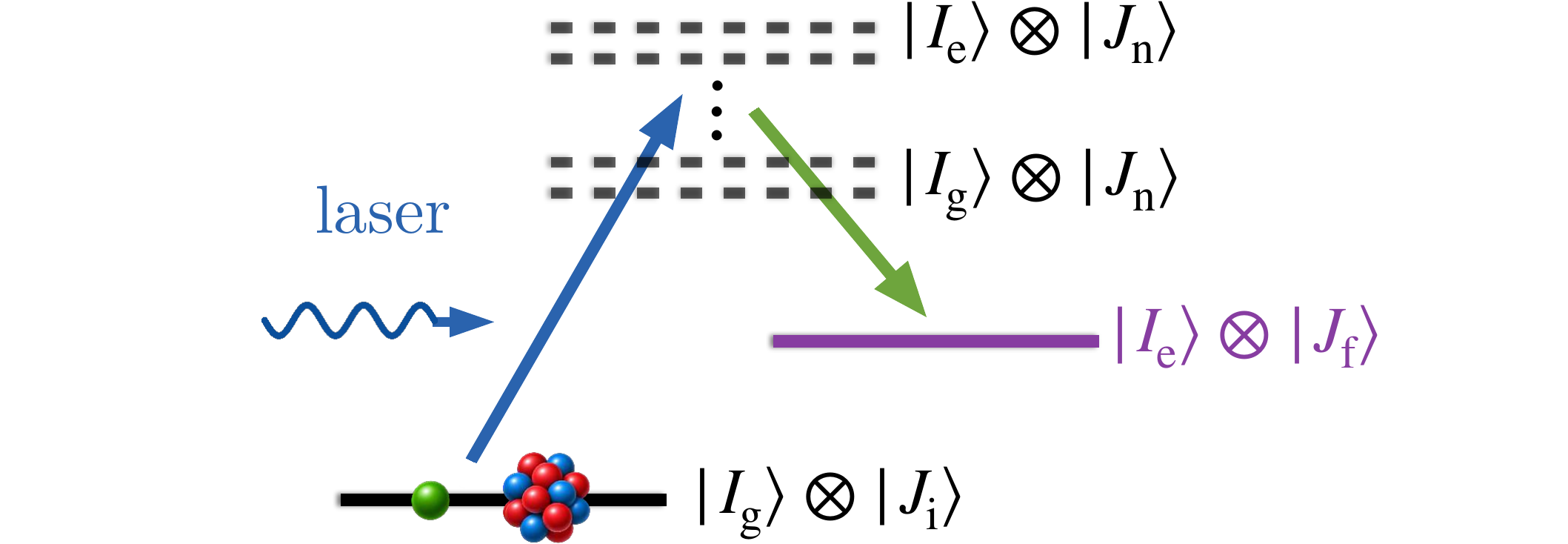}\\[1mm]
    \caption{Schematic illustration of the EB mechanism, in which nuclear excitation from $\ket{I_\mathrm{g}}\otimes\ket{J_\mathrm{i}}$ to $\ket{I_\mathrm{e}}\otimes\ket{J_\mathrm{f}}$ is driven by a laser field and mediated by virtual intermediate states through the nucleus-electron interaction. $|I_{\mathrm{g/e}}\rangle$ denote the nuclear ground/isomeric states, and $|J_{\mathrm{i/n/f}}\rangle$ the initial/virtual intermediate/final electronic states.}
 \label{fig:EB_models}
\end{figure}

In previous studies the EB excitation has been investigated primarily through perturbative calculations of hyperfine-unresolved transition rates \cite{Tkalya1992,Matinyan1998,Campbell2009,Porsev2010,Muller2017,Borisyuk2019,Bilous2020,Porsev2021,Cai2021,Dzyublik2022,Li2023,Dzuba2025a,Dzuba2025,Kirschbaum2026}.
Because hyperfine splittings in low-charge-state $^{229}\mathrm{Th}$ ions range from hundreds of MHz to tens of GHz \cite{Campbell2011,Safronova2013,Thielking2018,Li2021HFS,Dzuba2023HFS,Yamaguchi2024,Zitzer2025,Xu2026}, lasers tuned to the fine-structure transition frequencies require sufficiently broad linewidths to cover the relevant hyperfine components. However, these studies have not explicitly accounted for the effects of such laser linewidths and spontaneous electronic decay on the excitation dynamics \cite{Tkalya1992,Matinyan1998,Campbell2009,Porsev2010,Muller2017,Borisyuk2019,Bilous2020,Porsev2021,Cai2021,Dzyublik2022,Li2023,Dzuba2025a,Dzuba2025,Kirschbaum2026}, both of which may significantly affect isomeric population transfer. In contrast, Ref.~\cite{Wang2024} introduced the hyperfine electronic bridge (HEB) scheme by incorporating the hyperfine structure and predicted efficient nuclear excitation, without accounting for finite laser linewidths. HEB transitions were subsequently shown to offer opportunities for searches for new physics \cite{Wang2025}. Consequently, two related and important questions remain open: what excitation efficiency conventional EB schemes can achieve in practical experiments, and whether hyperfine resolution is essential for efficient nuclear excitation and, if so, how narrow the laser linewidths must be. Continued advances in ion-trap experiments \cite{Maurya2026,Campbell2011,Zitzer2024,Moritz2025,Li2025Trap,Shigekawa2026} make resolving these fundamental questions increasingly urgent.

In this Letter, we go beyond perturbative calculations by developing a quantum-optical four-level model for two-photon EB excitation in $^{229}\mathrm{Th}^{q+}$ ions (see Fig.~\ref{fig:four_level_models}), incorporating finite laser linewidths and electronic decay. To establish the efficiency limits of EB schemes, we derive two complementary analytical upper bounds on the isomeric population without explicitly solving the system dynamics. These bounds reveal that broad laser linewidths and strong electronic decay severely limit nuclear excitation, regardless of the temporal profiles of the driving fields. For typical EB parameters, the upper bounds for $^{229}\mathrm{Th}^{2+,3+}$ are $4.4\times10^{-2}$ and $4.2\times10^{-4}$, respectively. Even when electronic decay is negligible, as in $^{229}\mathrm{Th}^{35+}$, the upper limit is $1/3$ in the rate-equation regime. To overcome these intrinsic limitations, we investigate HEB schemes in $^{229}\mathrm{Th}^{2+,3+}$ under finite laser linewidths. Although the steady-state isomeric population vanishes under time-independent driving, time-dependent stimulated Raman adiabatic passage (STIRAP) \cite{Kuklinski1989,Bergmann1998,Vitanov2017} achieves excitation efficiencies exceeding $90\%$ with sufficiently narrow laser linewidths. Our results provide theoretical guidance for experimental verification of the EB mechanism and HEB transitions in the near future, paving the way for HEB-based searches for new physics \cite{Wang2025,Luo2026}.

% ===========================================================================

\textit{Model---}We construct a quantum-optical four-level model of two-photon EB excitation in $^{229}\mathrm{Th}^{q+}$ ions, as illustrated in Fig.~\ref{fig:four_level_models}, to nonperturbatively investigate the excitation dynamics under finite laser linewidths and electronic decay. Following the conventional EB description, the system states $|i\rangle$ ($i=1,2,3,4$) are represented as nucleus-electron product states \cite{Porsev2010}. The system is initially in $|1\rangle$, and the electron-assisting laser drives the electronic transition to $|2\rangle$ with Rabi frequency $\Omega_\mathrm{e}(t)$, while the nucleus remains in its ground state. The bridge-assisting laser then drives the nuclear transition from $|2\rangle$ to the isomeric state $|3\rangle$ via the EB mechanism with Rabi frequency $\Omega_\mathrm{b}(t)$. Since the direct transition between the product states $|2\rangle$ and $|3\rangle$ is forbidden by the orthogonality of the nuclear states, the nucleus-electron interaction enables this otherwise forbidden transition through virtual intermediate states $|n\rangle$, as shown in Fig.~\ref{fig:four_level_models}. The electronically excited state $|2\rangle$ undergoes spontaneous decay to $|1\rangle$ at rate $\kappa_{21}$ and to other electronic states at a total rate $\kappa_{24}$. The latter decay channels are represented by an effective loss state $|4\rangle$. The specific ionic states and electronic levels are discussed in a later section and the Supplemental Material \cite{SuppMater}\nocite{FroeseFischer2019}.

To account for finite laser linewidths, we model the driving fields as $E_\alpha(t)=\mathcal E_\alpha(t)\cos[\omega_\alpha t+\phi_\alpha(t)]$, each associated with a Rabi frequency $\Omega_\alpha(t)$ ($\alpha=\mathrm{e}, \mathrm{b}$). Here, $\mathcal E_\alpha(t)$, $\omega_\alpha$, and $\phi_\alpha(t)$ denote the electric-field amplitude, laser frequency, and stochastic phase, respectively. The phase fluctuations are assumed to be independent Gaussian white noise, satisfying $\langle\dot\phi_\alpha(t)\rangle=0$ and $\langle\dot\phi_\alpha(t)\dot\phi_\beta(t')\rangle=\gamma_\alpha\delta_{\alpha\beta}\delta(t-t')$, where $\gamma_\alpha$ denotes the corresponding laser linewidth and angular brackets indicate the noise average. By averaging over the phase noise using Novikov's theorem \cite{Novikov1965,Budini2000,Chenu2017}, we obtain the following quantum master equation for the four-level system ($\hbar=1$):
\begin{equation}
\begin{aligned}
\dot\rho=&-\mathrm{i}[H(t),\rho]
+\gamma_\mathrm{e}\mathcal D[\sigma_{22}+\sigma_{33}]\rho+\gamma_\mathrm{b}\mathcal D[\sigma_{33}]\rho
+\mathcal L\rho,
\end{aligned}
\label{eq:master_equation}
\end{equation}
where $\sigma_{ij}=|i\rangle\langle j|$, and $\mathcal D[L]\rho=L\rho L^\dagger
-\tfrac12\{L^\dagger L,\rho\}$ denotes the Lindblad dissipator. The superoperators $\mathcal D[\sigma_{33}]$ and $\mathcal D[\sigma_{22}+\sigma_{33}]$ account for laser linewidths, while $\mathcal{L}$ describes electronic decay. The rotating-frame Hamiltonian within the rotating-wave approximation is given by
\begin{equation}
H(t)=\delta_\mathrm{e}\sigma_{22}+(\delta_\mathrm{e}+\delta_\mathrm{b})\sigma_{33}
+\left[\Omega_\mathrm{e}(t)\sigma_{21}
+\Omega_\mathrm{b}(t)\sigma_{32}+\mathrm{H.c.}\right].
\label{eq:H}
\end{equation}
Here, $\delta_\mathrm{e}=E_2-E_1-\omega_\mathrm{e}$ and
$\delta_\mathrm{b}=E_3-E_2-\omega_\mathrm{b}$ are the single-photon detunings, with $E_j$ denoting the energy of state $|j\rangle$. The detailed derivation of Eq.~\eqref{eq:master_equation} and the explicit form of the superoperator $\mathcal L$ are provided in the Supplemental Material \cite{SuppMater}.
\begin{figure}[t!]
	\centering
	\includegraphics[width=0.92\columnwidth]{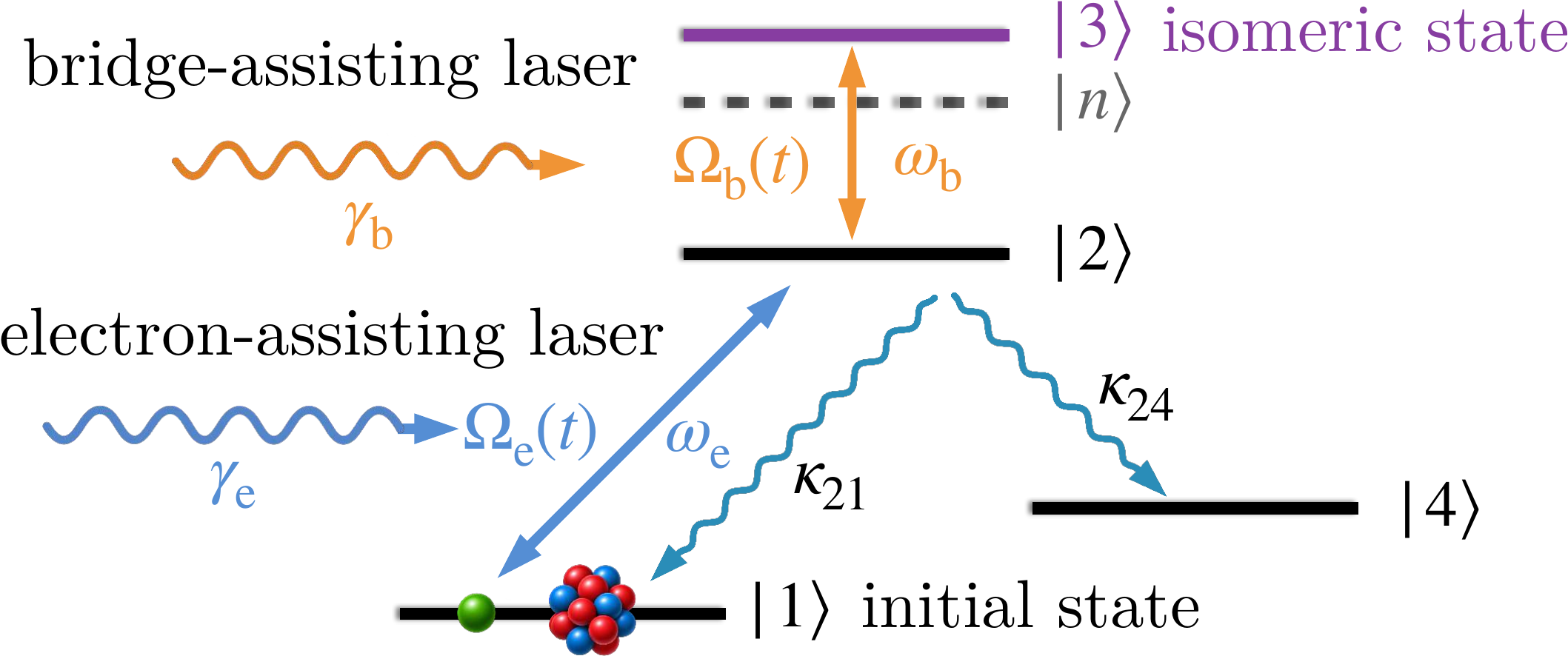}
	\caption{Schematic of the quantum-optical four-level model for two-photon EB excitation in $^{229}\mathrm{Th}^{q+}$ ions. The states $|1\rangle$, $|2\rangle$, and $|4\rangle$ are nucleus-electron product states associated with the nuclear ground state, whereas $|3\rangle$ is associated with the isomeric state. The system is initially prepared in $|1\rangle$. The electron-assisting laser drives the electronic transition $|1\rangle\leftrightarrow|2\rangle$, whereas the bridge-assisting laser drives the EB transition $|2\rangle\leftrightarrow|3\rangle$ via intermediate states $|n\rangle$. Spontaneous electronic decay from $|2\rangle$ to $|1\rangle$ and $|4\rangle$ occurs at rates $\kappa_{21}$ and $\kappa_{24}$, respectively.}
	\label{fig:four_level_models}
\end{figure}

%===========================================================================

\textit{General Bounds on EB Excitation Dynamics---}The quantum master equation in Eq.~\eqref{eq:master_equation} generally lacks an analytical solution, making it difficult to assess whether efficient hyperfine-unresolved EB excitation can be achieved by optimizing the continuous-wave (CW) irradiation duration or the shapes and timing of laser pulses. However, we show that two complementary upper bounds on the isomeric population $\rho_{33}(t)$ can be established without explicitly solving this equation. These bounds impose rigorous limits on the achievable nuclear excitation efficiency. Throughout this work, $\rho_{jj}$ denotes the population of state $|j\rangle$.

We first consider the case $\kappa_{24}>0$. From Eq.~\eqref{eq:master_equation}, we derive a rigorous inequality, $\rho_{33}(t)^2+C[1-\rho_{44}(t)]^2\le C$, where $C=\Omega_\mathrm{b,m}^2/(\gamma_\mathrm{m} \kappa_{24})$ is a constant, $\gamma_\mathrm{m}=\min\{\gamma_\mathrm{e}+\gamma_\mathrm{b},\gamma_\mathrm{b}+\kappa_{\mathrm{tot}}\}$ is related to the laser linewidths, $\Omega_\mathrm{b,m}=\max_{t_0\le s\le T}|\Omega_\mathrm{b}(s)|$ denotes the peak bridge Rabi frequency, and $\kappa_{\mathrm{tot}}=\kappa_{21}+\kappa_{24}$ is the total decay rate of $|2\rangle$. Using $\rho_{33}(t)\le1-\rho_{44}(t)$, which follows from population conservation, we obtain
\begin{equation}
		\rho_{33}(t)\le
	\frac{\Omega_\mathrm{b,m}}
			{	\sqrt{\Omega_\mathrm{b,m}^2+\gamma_\mathrm{m}\kappa_{24}}}.
	\label{eq:EB_bound}
\end{equation}
Remarkably, this bound holds at all times, regardless of the magnitude of $\Omega_{\mathrm{e}}(t)$ or the temporal profiles of $\Omega_\mathrm{e}(t)$ and $\Omega_\mathrm{b}(t)$. It demonstrates that broad laser linewidths and strong electronic decay can severely suppress nuclear excitation, thereby limiting the practical efficiency of conventional EB schemes. For the proof of Eq.~\eqref{eq:EB_bound}, see the Supplemental Material \cite{SuppMater}.

When $\kappa_{24}$ approaches zero, the bound in Eq.~\eqref{eq:EB_bound} approaches unity and becomes trivial. A complementary bound is therefore needed. Since a small $\kappa_{24}$ is typically accompanied by a small $\kappa_{21}$, and $|\Omega_\mathrm{e}|^2 \propto \kappa_{21}$, the condition $|\Omega_\mathrm{e}|\ll\gamma_\mathrm{e}$ can be satisfied. Moreover, for typical EB parameters, $|\Omega_\mathrm{b}|\ll\gamma_\mathrm{b}$ (see the next section). Under these conditions, the coherences in Eq.~\eqref{eq:master_equation} can be adiabatically eliminated, yielding the rate equation
\begin{equation}
	\begin{aligned}
		\dot{\rho}_{11}&=R_\mathrm{e}(t)(\rho_{22}-\rho_{11})+\kappa_{21}\rho_{22},\\
		\dot{\rho}_{22}&=R_\mathrm{e}(t)(\rho_{11}-\rho_{22})+R_\mathrm{b}(t)(\rho_{33}-\rho_{22})-\kappa_{\mathrm{tot}}\rho_{22},\\
		\dot{\rho}_{33}&=R_\mathrm{b}(t)(\rho_{22}-\rho_{33}),\\
		\dot{\rho}_{44}&=\kappa_{24}\rho_{22},
	\end{aligned}
	\label{eq:rate_equation}
\end{equation}
where $R_{\alpha}(t)=4|\Omega_{\alpha}(t)|^2(\gamma_{\alpha}+\kappa_{\mathrm{tot}})/\left[(\gamma_{\alpha}+\kappa_{\mathrm{tot}})^2+4\delta_{\alpha}^2\right]$ ($\alpha=\mathrm{e}, \mathrm{b}$) denotes the corresponding transition rate. The derivation and numerical validation of Eq.~\eqref{eq:rate_equation} are provided in the Supplemental Material \cite{SuppMater}.

From the rate equation, we derive a bound on the population of $\ket{2}$,
$\rho_{22}(t)\le R_\mathrm{e,m}[1-\rho_{33}(t)]/(2R_\mathrm{e,m}+\kappa_{\mathrm{tot}})$,
where $R_\mathrm{e,m}=\max_{t_0\le s\le T} R_\mathrm{e}(s)$ denotes the peak electronic transition rate. Substituting this bound into the equation for $\dot{\rho}_{33}$ in Eq.~\eqref{eq:rate_equation} and integrating, we obtain
\begin{equation}
	\begin{aligned}
		\rho_{33}(t)\le&
		\frac{R_\mathrm{e,m}}
		{3R_\mathrm{e,m}+\kappa_{\mathrm{tot}}}
		\left\{
		1-\exp\left[
		-\frac{(3R_\mathrm{e,m}+\kappa_{\mathrm{tot}})B(t)}
		{2R_\mathrm{e,m}+\kappa_{\mathrm{tot}}}
		\right]
		\right\},
	\end{aligned}
	\label{eq:upper_bound}
\end{equation}
where $B(t)=\int_{t_0}^t R_\mathrm{b}(s)\dx s$. This bound establishes that $\rho_{33}(t)\le 1/3$ at all times, regardless of the laser pulse shapes or their relative delay. Strong electronic decay or limited irradiation time can further reduce the maximum achievable EB excitation efficiency below $1/3$. Together, Eqs.~\eqref{eq:EB_bound} and \eqref{eq:upper_bound} reveal fundamental limitations of conventional
EB schemes that cannot be overcome by time-dependent control strategies. See the Supplemental Material \cite{SuppMater} for the proof of Eq.~\eqref{eq:upper_bound}.

\textit{EB excitation in $^{229}\mathrm{Th}^{2+,3+,35+}$---}In general, hyperfine splittings tend to increase with ionic charge, whereas EB decay is stronger in low-charge-state ions. We therefore consider $^{229}\mathrm{Th}^{2+,3+}$,
whose EB decay rates are approximately $10^4$ \cite{Dzuba2025} and $20$ \cite{Porsev2010a,Muller2017}
times the bare nuclear decay rate, respectively. $^{229}\mathrm{Th}^{+}$ also exhibits strong EB decay but is not considered here due to its more complex electronic structure \cite{Dzuba2025a,Shigekawa2026}. Both $^{229}\mathrm{Th}^{2+}$ \cite{Safronova2014} and $^{229}\mathrm{Th}^{3+}$  \cite{Wang2024} exhibit strong electronic decay (with rates of tens of MHz). For comparison, we consider $^{229}\mathrm{Th}^{35+}$ as a representative highly charged ion \cite{Bilous2020,Porsev2021} with weak EB decay but negligible electronic decay on the timescale considered. The characteristic hyperfine splittings of $^{229}\mathrm{Th}^{2+,3+,35+}$ are approximately $1$ \cite{Thielking2018,Dzuba2023HFS,Xu2026}, $10$ \cite{Campbell2011,Safronova2013,Li2021HFS,Yamaguchi2024,Zitzer2025}, and $10$~GHz \cite{SuppMater}, respectively. The electronic levels for EB excitation in these ions are provided in the Supplemental Material \cite{SuppMater}.

The peak Rabi frequency $\Omega_{\mathrm{b},0}$ can be estimated from the EB decay rate $\Gamma_{\mathrm{EB}}$ as (in atomic units) 
\begin{equation}
\Omega_{\mathrm{b},0}\approx \frac{\mathcal E_{\mathrm{b},0}}{2}
\sqrt{\frac{3}{4}
\left(\frac{c}{\omega_\mathrm{b}}\right)^3
\Gamma_{\mathrm{EB}}},
\label{eq:Omega_b}
\end{equation}
where $\mathcal E_{\mathrm{b},0}$ denotes the constant value of $\mathcal E_\mathrm{b}(t)$ for CW lasers and its peak value for pulsed lasers. Watt-level CW lasers are available at photon energies of
$3.5$-$5.5$~eV \cite{Burkley2019,Wei2024}, yielding an intensity of
$I_0 = 5 \times 10^6~\mathrm{W/cm^2}$ when focused to $20~\mu\mathrm{m}^2$ at $1$~W. The resulting bridge Rabi frequencies $\Omega_{\mathrm{b},0}/2\pi$ are about $6.0$, $0.48$, and $1.3\times10^{-2}~\mathrm{MHz}$ for $^{229}\mathrm{Th}^{2+,3+,35+}$, respectively. These values of $\Omega_{\mathrm{b},0}$ are used throughout the following numerical calculations. Thus, $|\Omega_\mathrm{b}(t)|\ll\gamma_\mathrm{b}$ for conventional EB excitation. For convenience, the relevant parameters for these three ions are summarized in a table in the Supplemental Material \cite{SuppMater}.

Similarly, the peak electronic Rabi frequencies $\Omega_{\mathrm{e},0}$ can be estimated from the $|2\rangle\to|1\rangle$ decay rates $\kappa_{21}$. At the same laser intensity of $5\times10^6~\mathrm{W/cm^2}$, $\Omega_{\mathrm{e},0}/2\pi$ are tens of GHz for $^{229}\mathrm{Th}^{2+,3+}$. For $^{229}\mathrm{Th}^{35+}$, the much smaller decay rate $\kappa_{21}$ yields a value of only about $0.5$~MHz. Off-resonant excitation of the nearby electronic level is expected to remain weak at this intensity. These Rabi frequencies are unlikely to be substantially
exceeded in realistic experiments. Thus, the weak electronic decay in $^{229}\mathrm{Th}^{35+}$ is accompanied by weak electronic coupling, with $|\Omega_\mathrm{e}(t)| \ll \gamma_\mathrm{e}$ for hyperfine-unresolved EB excitation.

\begin{figure}[t!]
	\centering
	\includegraphics[width=0.49\linewidth]{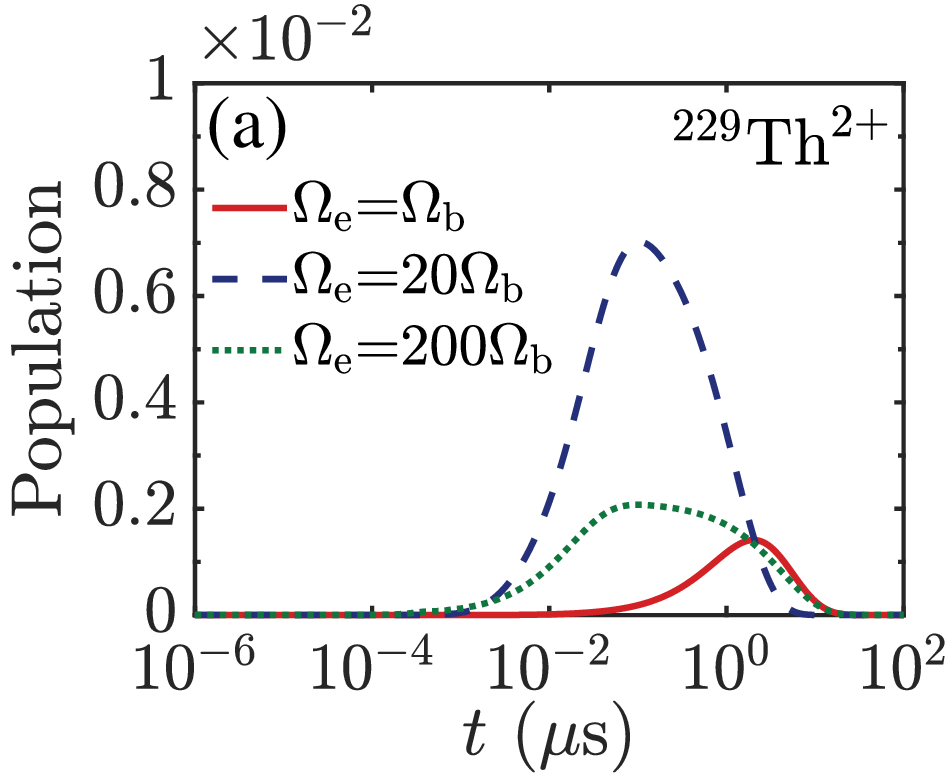}{\hspace{-0.2em}}
	\includegraphics[width=0.49\linewidth]{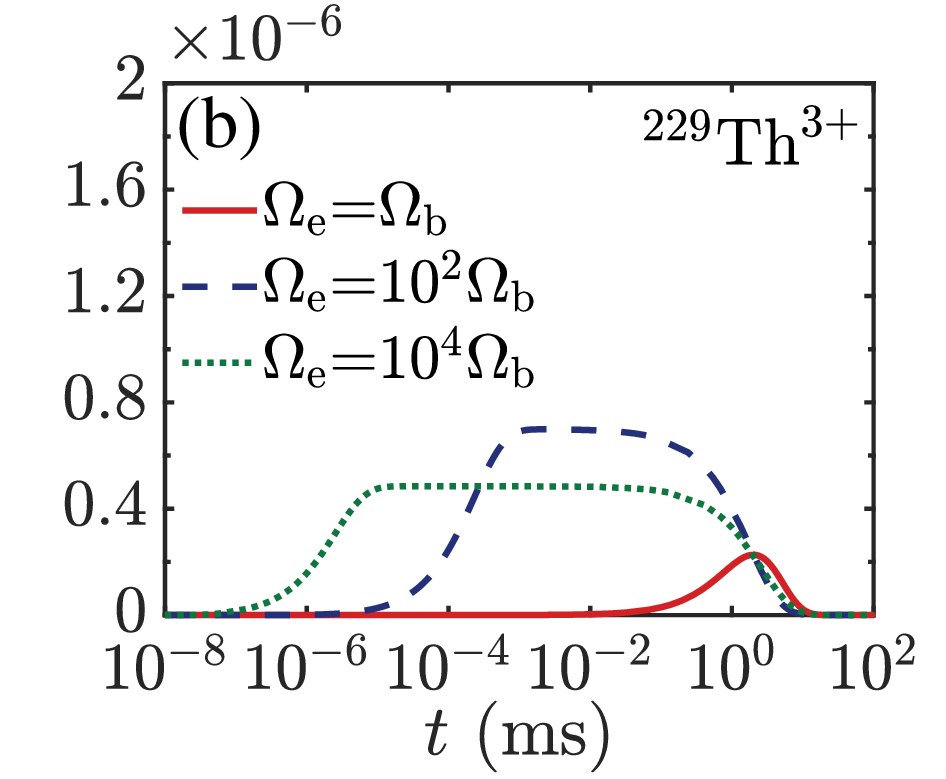}{\vspace{-0.2em}}
	\includegraphics[width=0.49\linewidth]{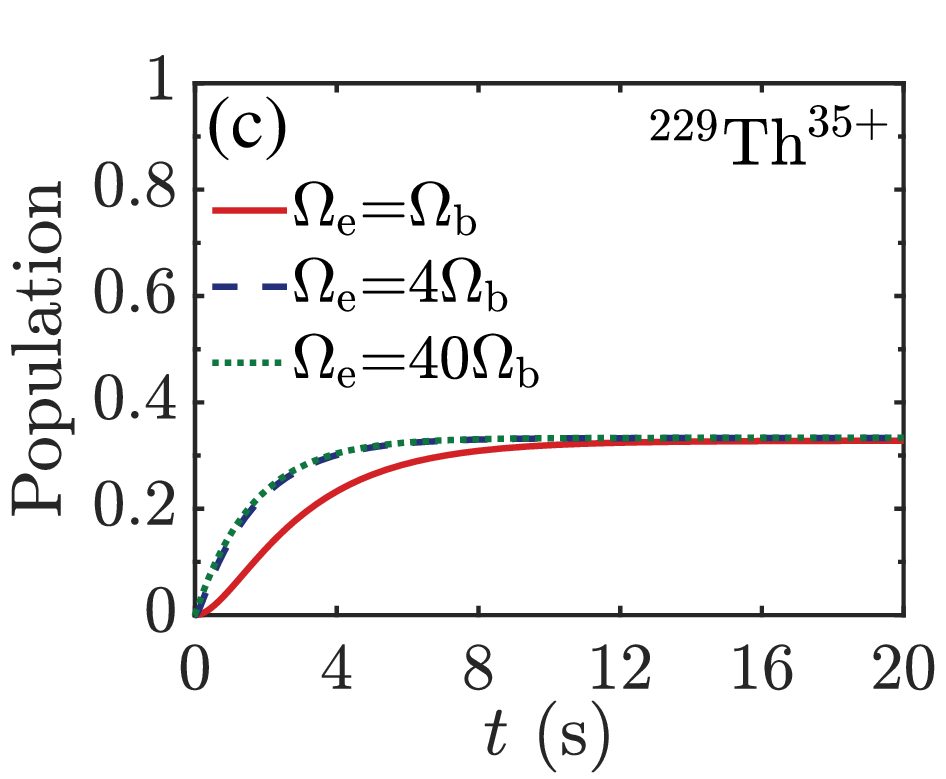}{\hspace{-0.2em}}
	\includegraphics[width=0.49\linewidth]{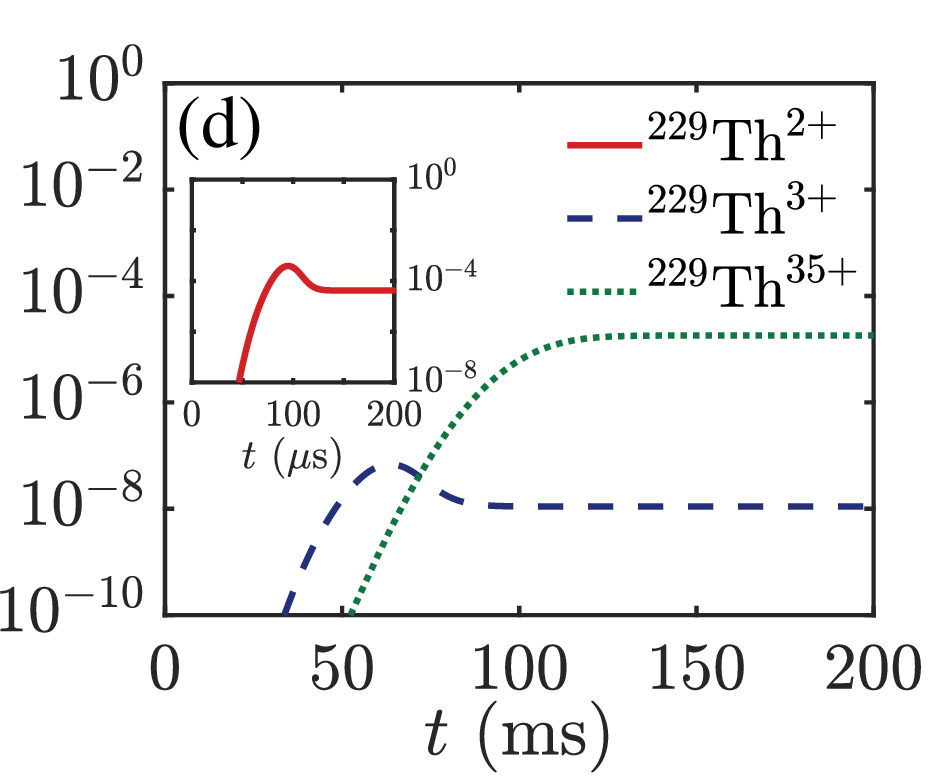}
	\caption{Isomeric population $\rho_{33}(t)$ as a function of time under the EB excitation scheme, with (a)--(c) for CW laser driving and (d) for Gaussian pulsed laser driving. The laser linewidths are $\gamma_\mathrm{e}/2\pi=\gamma_\mathrm{b}/2\pi=1~\mathrm{GHz}$ for $^{229}\mathrm{Th}^{2+}$ and $10~\mathrm{GHz}$ for $^{229}\mathrm{Th}^{3+,35+}$. In (a)--(c), different ratios of Rabi frequencies $\Omega_\mathrm{e}/\Omega_\mathrm{b}$ are considered, as indicated in the legends. In (d), $\Omega_{\mathrm{e},0}=\Omega_{\mathrm{b},0}$ is chosen for STIRAP.}
	\label{fig:large}
\end{figure}

We investigate the EB excitation dynamics in $^{229}\mathrm{Th}^{2+,3+,35+}$ by numerically solving the four-level quantum master equation in Eq.~\eqref{eq:master_equation}. We adopt laser linewidths of $1~\mathrm{GHz}$ for $^{229}\mathrm{Th}^{2+}$ and $10~\mathrm{GHz}$ for the other two ions, with $\gamma_\mathrm{e}=\gamma_\mathrm{b}$ and $\delta_\mathrm{e}=\delta_\mathrm{b}=0$ for simplicity. Figures~\ref{fig:large}(a)–(c) show the isomeric populations under CW laser excitation, while Fig.~\ref{fig:large}(d) presents the results for time-dependent control using STIRAP.

Under CW laser excitation, Eq.~\eqref{eq:EB_bound} gives upper bounds of approximately $4.4\times10^{-2}$ and $4.2\times10^{-4}$ for $^{229}\mathrm{Th}^{2+,3+}$, respectively. The numerical peak isomeric populations in Figs.~\ref{fig:large}(a) and (b) remain below $10^{-2}$ and $10^{-6}$ over the considered range of $\Omega_\mathrm{e}$, consistent with these bounds. The curves within the rate-equation regime also satisfy the tighter bound in Eq.~\eqref{eq:upper_bound}, including those at $\Omega_\mathrm{e}/\Omega_\mathrm{b}=1$ and $20$ for $^{229}\mathrm{Th}^{2+}$, and $1$ and $10^2$ for $^{229}\mathrm{Th}^{3+}$. In both ions, irreversible loss to $|4\rangle$ eventually
reduces the isomeric population to zero. In contrast, for $^{229}\mathrm{Th}^{35+}$ with $\kappa_{24}=0$, the isomeric population approaches $1/3$ at $\Omega_\mathrm{e}=\Omega_\mathrm{b}$, saturating the long-time bound in Eq.~\eqref{eq:upper_bound}.
Increasing $\Omega_\mathrm{e}/\Omega_\mathrm{b}$ to $4$ and $40$ accelerates the approach to steady state without leaving the rate-equation regime.

For the time-dependent excitation in Fig.~\ref{fig:large}(d), we employ Gaussian pulses $\Omega_\alpha(t)=\Omega_{\alpha,0}\exp[-(t-t_\alpha)^2/(2T^2)]$ ($\alpha=\mathrm{e}, \mathrm{b}$), with equal peak amplitudes $\Omega_{\mathrm{e},0}=\Omega_{\mathrm{b},0}$ and the bridge-assisting pulse preceding the electron-assisting pulse. The pulse parameters $(T,t_\mathrm{b},t_\mathrm{e})$ are
$(22,84,116)~\mu\mathrm{s}$,
$(18,55,82)~\mathrm{ms}$, and
$(22,84,116)~\mathrm{ms}$ for
$^{229}\mathrm{Th}^{2+,3+,35+}$, respectively. Since both peak Rabi frequencies are well below the laser linewidths, the rate-equation bound in Eq.~\eqref{eq:upper_bound} applies. The peak isomeric populations for $^{229}\mathrm{Th}^{2+,3+,35+}$ are
$3.9\times10^{-4}$, $6.9\times10^{-8}$,
and $1.8\times10^{-5}$, respectively,
all lower than those under CW laser excitation. For $^{229}\mathrm{Th}^{35+}$, this reduction  mainly results from the finite pulse duration, which limits the integrated bridge transition rate $B(\infty)$ and further tightens the bound in Eq.~\eqref{eq:upper_bound}.

Together, the CW and pulsed results show that neither increasing $\Omega_\mathrm{e}$ nor employing STIRAP overcomes the limitations of hyperfine-unresolved EB excitation. For $^{229}\mathrm{Th}^{2+,3+}$, the peak isomeric populations remain below $10^{-2}$ and $10^{-6}$, respectively. Given the limited number of trapped thorium ions, typically ranging from tens to a few hundred in precision-spectroscopy experiments \cite{Campbell2011,Zitzer2024,Zitzer2025,Shigekawa2026}, such weak excitation would be difficult to detect. For $^{229}\mathrm{Th}^{35+}$, the low EB excitation efficiency and the lack of experimental preparation and trapping
pose additional challenges. Thus, the realization of conventional EB schemes remains challenging under current experimental conditions.
\begin{figure}[t!]
	\centering
	\includegraphics[width=0.5\linewidth]{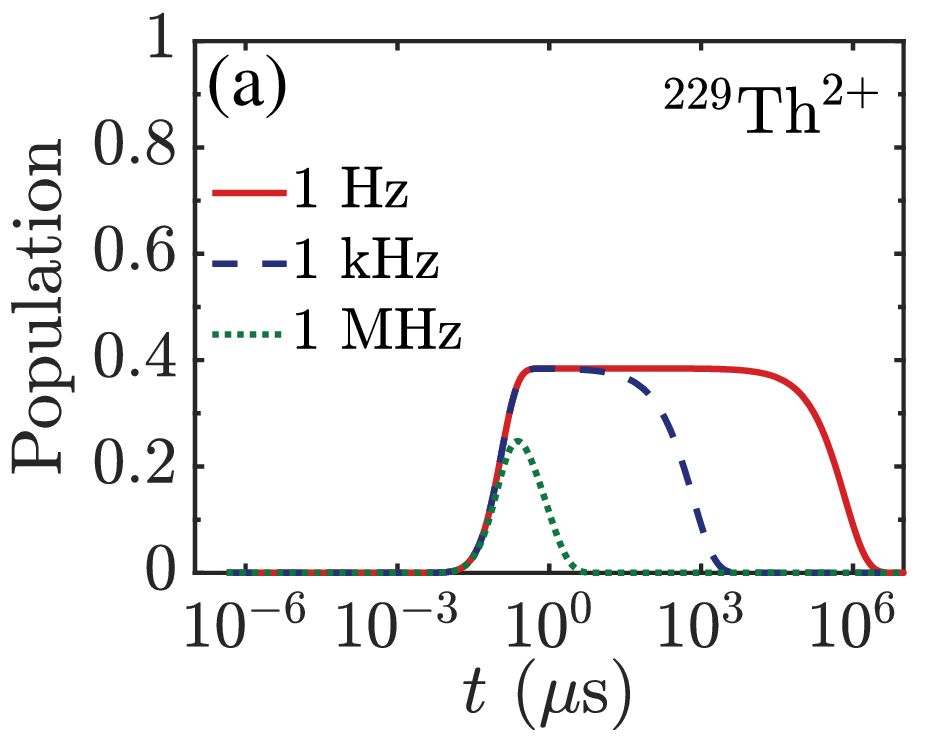}{\hspace{-0.3em}}
	\includegraphics[width=0.5\linewidth]{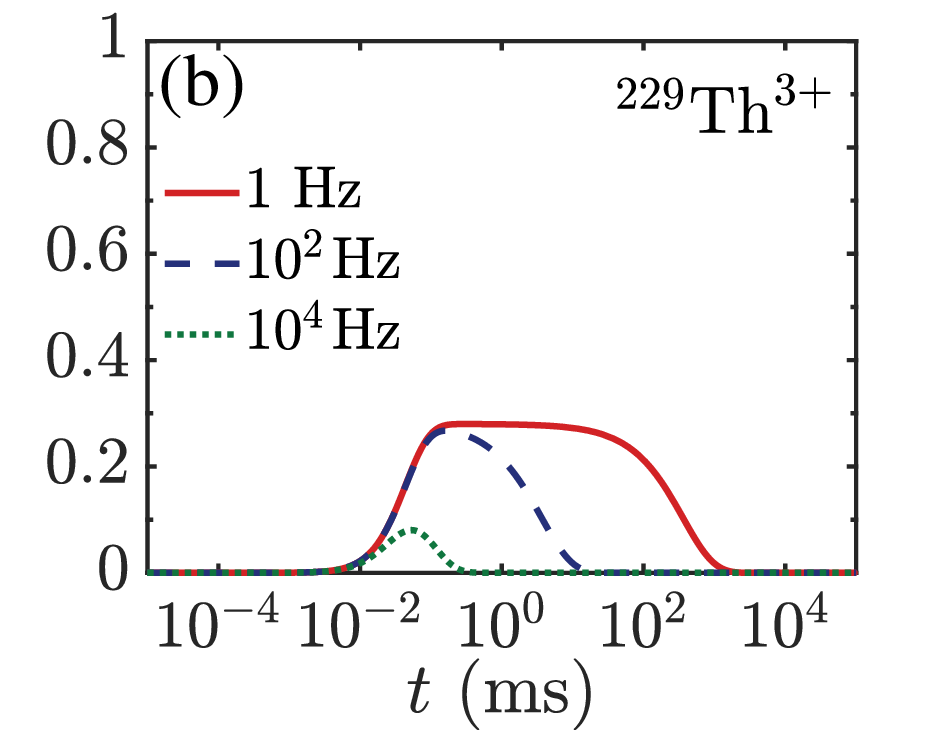}{\hspace{-1em}}
	\caption{Isomeric population $\rho_{33}(t)$ as a function of time under the HEB excitation scheme with CW laser driving. The laser linewidths are $\gamma_\mathrm{e}/2\pi=\gamma_\mathrm{b}/2\pi=1~\mathrm{Hz}$, $1~\mathrm{kHz}$, and $1~\mathrm{MHz}$ for $^{229}\mathrm{Th}^{2+}$ (a), and $1$, $10^2$, and $10^4~\mathrm{Hz}$ for $^{229}\mathrm{Th}^{3+}$ (b).}
	\label{fig:narrow_CW}
\end{figure}

\textit{HEB excitation in $^{229}\mathrm{Th}^{2+,3+}$---}To achieve efficient nuclear excitation, we turn to the HEB excitation scheme. Since $^{229}\mathrm{Th}^{2+,3+}$ are experimentally more accessible than $^{229}\mathrm{Th}^{35+}$, we investigate their HEB excitation dynamics to guide experiments in the near future. In this case, the states $|1\rangle$, $|2\rangle$, and $|3\rangle$ in the four-level model now represent selected hyperfine sublevels, each described by a dressed hyperfine state \cite{Wang2024,Wang2025,Zhou2026}. The corresponding laser resonance frequencies are also shifted by the hyperfine splittings, representing another important distinction between HEB and conventional EB schemes. The Hamiltonian retains the form of Eq.~\eqref{eq:H}, while the Rabi frequencies depend on the selected hyperfine transitions. Since the Rabi frequencies differ only slightly from the representative values used in the preceding section, we retain the same parameters in the following analysis.

The upper bound in Eq.~\eqref{eq:EB_bound} highlights the importance of narrow linewidths for both the electron-assisting and bridge-assisting lasers and provides a quantitative criterion for efficient HEB excitation. Assuming $\gamma_\mathrm{e}=\gamma_\mathrm{b}$ for simplicity and requiring the upper bound to exceed $90\%$, we obtain linewidth thresholds of approximately $\gamma_\mathrm{b}/2\pi=240~\mathrm{kHz}$ and $207~\mathrm{Hz}$ for $^{229}\mathrm{Th}^{2+,3+}$, respectively. Thus, these linewidth thresholds provide necessary but not sufficient conditions for efficient excitation, while the actual efficiency must be evaluated numerically.

\begin{figure}[t!]
	\centering
	\includegraphics[width=0.5\linewidth]{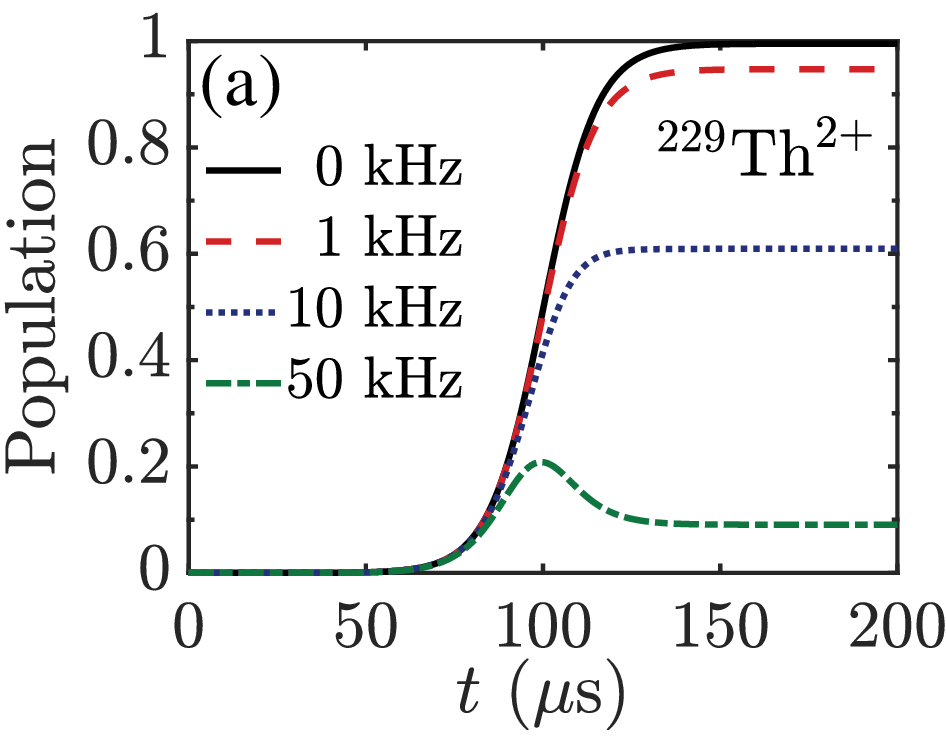}{\hspace{-0.3em}}
	\includegraphics[width=0.5\linewidth]{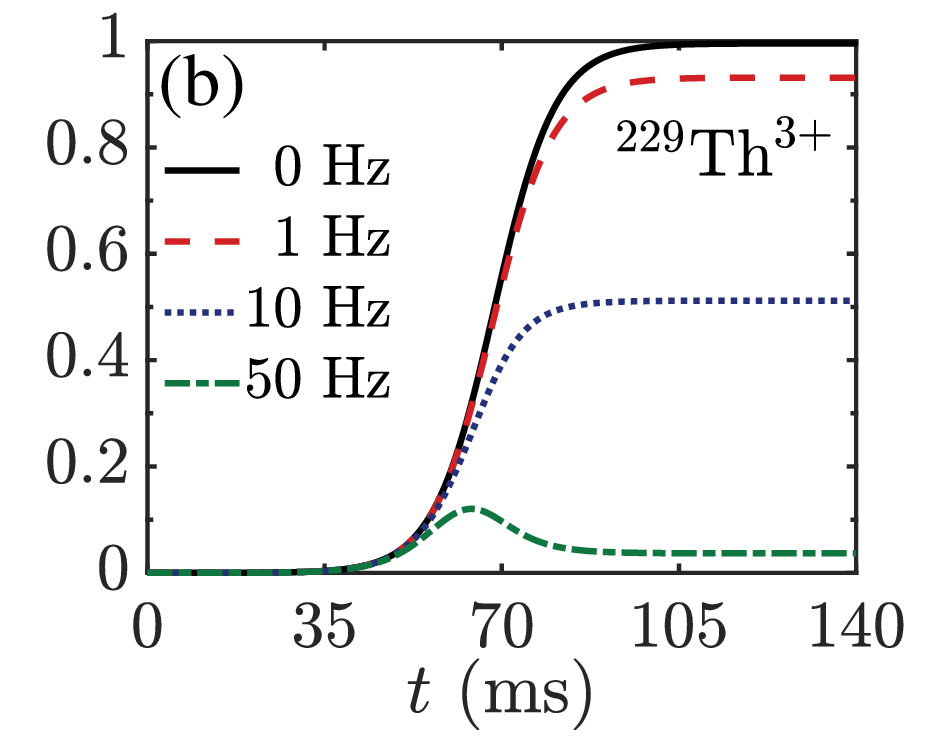}{\hspace{-1em}}
	\caption{Isomeric population $\rho_{33}(t)$ as a function of time under the HEB excitation scheme using STIRAP with Gaussian pulses. The laser linewidths are $\gamma_\mathrm{e}/2\pi=\gamma_\mathrm{b}/2\pi=1$, $10$, and $50~\mathrm{kHz}$ for $^{229}\mathrm{Th}^{2+}$ (a), and $1$, $10$, and $50~\mathrm{Hz}$ for $^{229}\mathrm{Th}^{3+}$ (b). The results for zero laser linewidth are also shown.}
	\label{fig:narrow_STIRAP}
\end{figure}

To this end, we first consider resonant CW laser driving with $\Omega_\mathrm{e}=\Omega_\mathrm{b}$, as shown in Figs.~\ref{fig:narrow_CW}(a) and \ref{fig:narrow_CW}(b). Setting $\gamma_\mathrm{e}=\gamma_\mathrm{b}$, we vary the laser linewidth from $1~\mathrm{MHz}$ to $1~\mathrm{Hz}$ for $^{229}\mathrm{Th}^{2+}$ and from $10~\mathrm{kHz}$ to $1~\mathrm{Hz}$ for $^{229}\mathrm{Th}^{3+}$. As expected, narrower linewidths yield higher peak isomeric
populations. Across the linewidths considered, the peak
isomeric populations attain maximum values of approximately
$38.4\%$ and $28.0\%$ for $^{229}\mathrm{Th}^{2+,3+}$,
respectively, only when the linewidths fall below the
thresholds identified above. However, for any finite linewidth and $\kappa_{24}\neq0$, the steady-state solution of the quantum master equation in Eq.~\eqref{eq:master_equation} has $\rho_{33}=0$. Consequently, the isomeric populations eventually decay to zero at long times.

To further improve the excitation efficiency, we employ the quantum control method of STIRAP, which exploits adiabatic dark-state evolution to suppress decay losses from the intermediate state $|2\rangle$ \cite{Kuklinski1989,Bergmann1998,Vitanov2017}. Using the same pulse parameters as in Fig.~\ref{fig:large}(d), we find that the excitation efficiency increases as the laser linewidths decrease, as shown in Figs.~\ref{fig:narrow_STIRAP}(a) and (b). At linewidths of $\gamma_\mathrm{e}/2\pi=\gamma_\mathrm{b}/2\pi=1~\mathrm{kHz}$ for $^{229}\mathrm{Th}^{2+}$ and $1~\mathrm{Hz}$ for $^{229}\mathrm{Th}^{3+}$, the isomeric populations reach $94.7\%$ and $93.1\%$, respectively, approaching the zero-linewidth limit of approximately $99.5\%$ for both ions. These linewidths are well below the corresponding thresholds derived above. Our results highlight the importance of combining HEB schemes with quantum control to achieve efficient nuclear excitation in practical experiments with finite laser linewidths.

%===========================================================================

\textit{Conclusion---}A quantum-optical four-level model explicitly incorporating finite laser linewidths and electronic decay is established for two-photon EB excitation in $^{229}\mathrm{Th}^{q+}$ ions. Within this framework, two complementary analytical upper bounds on the isomeric population are derived, enabling a quantitative assessment of the efficiency limits of conventional EB schemes without explicitly solving the system dynamics. Both analytical and numerical results reveal the intrinsic limitations of conventional EB excitation that cannot be overcome by time-dependent control methods. Specifically, for $^{229}\mathrm{Th}^{2+,3+}$, broad laser linewidths and strong electronic decay limit the isomeric populations to below $4.4\times10^{-2}$ and $4.2\times10^{-4}$, respectively, regardless of the temporal profiles of the driving fields. For $^{229}\mathrm{Th}^{35+}$, the population remains bounded by $1/3$ despite negligible electronic decay. In contrast, HEB excitation combined with STIRAP suppresses electronic decay losses, achieving isomeric populations of $94.7\%$ and $93.1\%$ at laser linewidths of $1~\mathrm{kHz}$ and $1~\mathrm{Hz}$ for $^{229}\mathrm{Th}^{2+}$ and $^{229}\mathrm{Th}^{3+}$, respectively. Our findings highlight the importance of hyperfine resolution for efficient nuclear excitation and provide guidance for future HEB experiments and searches for new physics.

%=====================================================================

\textit{Acknowledgments---}Wu Wang thanks Prof. Yong Li for helpful discussions. This work was supported by the Strategic Priority Research Program of the Chinese Academy of Sciences (Grant No. XDB0920000), the STU Scientific Research Initiation Grant (Grant No. NTF25003T), and the National Natural Science Foundation of China (Grant Nos. 12605042, 12264046).
%% =====================================================================

\bigskip
\noindent\textit{Data availability---}The data supporting this study's findings are available within the article.

% ===========================================================================
\putbib[refs]
\onecolumngrid  
\clearpage      
\end{bibunit}

% ==================== SUPPLEMENTAL MATERIAL ====================
\onecolumngrid
\begin{bibunit}[apsrev4-2]
\HEBBibScope{supp}
\HEBSupplementSetup
\setcounter{page}{1}
\linespread{1.1}\selectfont
\setcounter{section}{0}
\setcounter{equation}{0}
\setcounter{figure}{0}
\setcounter{table}{0}
\setcounter{footnote}{0}
\setcounter{secnumdepth}{1}
\renewcommand{\thesection}{S\arabic{section}}
\renewcommand{\theequation}{S\arabic{equation}}
\renewcommand{\thefigure}{S\arabic{figure}}
\renewcommand{\thetable}{S\Roman{table}}
\renewcommand{\theHsection}{supp.\arabic{section}}
\renewcommand{\theHequation}{supp.\arabic{equation}}
\renewcommand{\theHfigure}{supp.\arabic{figure}}
\renewcommand{\theHtable}{supp.\arabic{table}}
\renewcommand{\bibnumfmt}[1]{[S#1]}
\renewcommand{\citenumfont}[1]{S#1}

\raggedbottom

\title{\texorpdfstring{Supplemental Material for ``Crucial Role of Hyperfine Resolution in Electronic Bridge Excitation of the $^{229}$Th Nucleus''}{ }}

\author{Yan Zhang (张彦)}
\email[These authors contributed equally to this work.]{ }
\affiliation{\it Key Laboratory of Atomic and Molecular Physics $\&$ Functional Materials of Gansu Province, College of Physics and Electronic Engineering, Northwest Normal University, Lanzhou 730070, China}

\author{Dongni Chen (陈冬妮)}
\email[These authors contributed equally to this work.]{ }
\affiliation{\it Research Center for Advanced Optics and Photoelectronics, Department of Physics, College of Science, Shantou University, Shantou 515063, China}

\author{Wu Wang (王武)}
\email[Corresponding author: ]{wangwu@itp.ac.cn}
\affiliation {\it Institute of Theoretical Physics, Chinese Academy of Sciences, Beijing 100190, China}

\author{Shan-Gui Zhou (周善贵)}
\email[Corresponding author: ]{sgzhou@itp.ac.cn}
\affiliation {\it Institute of Theoretical Physics, Chinese Academy of Sciences, Beijing 100190, China}
\affiliation {\it School of Physical Sciences, University of Chinese Academy of Sciences, Beijing 100049, China}
\affiliation {\it School of Nuclear Science and Technology, University of Chinese Academy of Sciences, Beijing 100049, China}

\date{\today}
\maketitle

In this Supplemental Material, we provide detailed derivations and
additional results supporting the main text.
In Sec.~\ref{app:master}, we derive the quantum master equation in Eq.~(1) of the
main text, including laser phase noise and spontaneous electronic decay.
In Secs.~\ref{app:exact_bound} and~\ref{app:rate}, we present detailed proofs of the two upper bounds
on the isomeric population given in Eqs.~(3) and (5) of the main text,
respectively.
In Sec.~\ref{app:atomic}, we present the electronic level structures and corresponding parameters for two-photon EB excitation in
$^{229}\mathrm{Th}^{2+}$, $^{229}\mathrm{Th}^{3+}$, and
$^{229}\mathrm{Th}^{35+}$.
In Sec.~\ref{app:numerics}, we provide numerical verification of the rate-equation approximation.

\section{Derivation of the quantum master equation in the main text}
\label{app:master}

To account for finite laser linewidths, we introduce stochastic phases into the driving fields,
\begin{equation}
	E_\alpha(t)=\mathcal E_\alpha(t)
	\cos[\omega_\alpha t+\phi_\alpha(t)],
	\qquad \alpha=\mathrm{e}, \mathrm{b}.
\end{equation}
The frequency fluctuations are modeled as independent Gaussian white noise satisfying
\begin{equation}
	\begin{aligned}
		\langle\dot\phi_\alpha(t)\rangle&=0,\\
		\langle\dot\phi_\alpha(t)\dot\phi_\beta(t')\rangle
		&=\gamma_\alpha\delta_{\alpha\beta}\delta(t-t'),
	\end{aligned}
\end{equation}
where $\gamma_\alpha$ is the laser linewidth.

In the rotating frame, the stochastic phases enter the Rabi couplings as 
\begin{equation}
	H_\phi(t)
	=\delta_\mathrm{e}\sigma_{22}+(\delta_\mathrm{e}+\delta_\mathrm{b})\sigma_{33}
	+\left[\Omega_\mathrm{e}(t)\mathrm{e}^{-\mathrm{i}\phi_\mathrm{e}(t)}\sigma_{21}
	+\Omega_\mathrm{b}(t)\mathrm{e}^{-\mathrm{i}\phi_\mathrm{b}(t)}\sigma_{32}
	+\mathrm{H.c.}\right].
\end{equation}
These phases can be removed by the unitary transformation
\begin{equation}
	U_\phi(t)=
	\sigma_{11}
	+e^{-\mathrm{i}\phi_\mathrm{e}(t)}\sigma_{22}
	+e^{-\mathrm{i}[\phi_\mathrm{e}(t)+\phi_\mathrm{b}(t)]}\sigma_{33}
	+\sigma_{44}.
\end{equation}
The transformed Hamiltonian is given by
\begin{equation}
	U_\phi^\dagger(t)H_\phi(t)U_\phi(t)
	-\mathrm{i}U_\phi^\dagger(t)\dot U_\phi(t)=H(t)+H_\mathrm{p}(t),
\end{equation}
where $H(t)$ is defined by Eq.~(2) in the main text, and the noise term is
\begin{equation}
	H_\mathrm{p}(t)
	=-\dot\phi_\mathrm{e}(t)(\sigma_{22}+\sigma_{33})
	-\dot\phi_\mathrm{b}(t)\sigma_{33}.
\end{equation}
The noise-dependent density matrix $\rho_\mathrm{I}$ then obeys the quantum master equation
\begin{equation}
	\dot\rho_\mathrm{I}=-\mathrm{i}[H(t)+H_\mathrm{p}(t),\rho_\mathrm{I}]+\mathcal L\rho_\mathrm{I},
	\label{eq:stochastic_master}
\end{equation}
where $\mathcal L$ describes spontaneous electronic decay and
$\mathcal L\rho_\mathrm{I}=\kappa_{21}\mathcal D[\sigma_{12}]\rho_\mathrm{I}+\kappa_{24}\mathcal D[\sigma_{42}]\rho_\mathrm{I}$,
with $\mathcal D[L]\rho_\mathrm{I}=L\rho_\mathrm{I} L^\dagger-\{L^\dagger L,\rho_\mathrm{I}\}/2$.

Since $H(t)$ and $\mathcal L$ are independent of the laser phase noise, ensemble averaging yields
\begin{equation}
\dot\rho
=-\mathrm{i}[H(t),\rho]
-\mathrm{i}\left\langle[H_\mathrm{p}(t),\rho_\mathrm{I}]\right\rangle
+\mathcal L\rho.
\end{equation}
Here, $\rho(t)=\langle\rho_\mathrm{I}(t)\rangle$ denotes the noise-averaged density matrix.
Evaluating the noise term  requires the correlations $\langle\dot\phi_\mathrm{e}(t)\rho_\mathrm{I}(t)\rangle$ and
$\langle\dot\phi_\mathrm{b}(t)\rho_\mathrm{I}(t)\rangle$. For the electron-assisting laser phase noise, applying Novikov's theorem \cite{Novikov1965,Budini2000,Chenu2017} to express the noise correlation in terms of functional derivatives yields
\begin{equation}
	\begin{aligned}
		\left\langle \dot{\phi}_\mathrm{e}(t)\rho_\mathrm{I}(t) \right\rangle
		={}&
		\left\langle \dot{\phi}_\mathrm{e}(t) \right\rangle
		\left\langle \rho_\mathrm{I}(t) \right\rangle+\int_0^t \mathrm{d}s
		\left[
		\left\langle \dot{\phi}_\mathrm{e}(t)\dot{\phi}_\mathrm{e}(s)\right\rangle
		\left\langle
		\frac{\delta\rho_\mathrm{I}(t)}{\delta\dot{\phi}_\mathrm{e}(s)}
		\right\rangle
		+
		\left\langle \dot{\phi}_\mathrm{e}(t)\dot{\phi}_\mathrm{b}(s)\right\rangle
		\left\langle
		\frac{\delta\rho_\mathrm{I}(t)}{\delta\dot{\phi}_\mathrm{b}(s)}
		\right\rangle
		\right]
		\\
		={}&
	\dfrac{	\gamma_\mathrm{e}}{2}	\left\langle
		\frac{\delta\rho_\mathrm{I}(t)}
		{\delta\dot\phi_\mathrm{e}(t)}
		\right\rangle,
	\end{aligned}
	\label{eq:novikov_e}
\end{equation}
where the factor $1/2$ follows from integrating the Dirac delta function using its even symmetry.
We take the functional derivative of the integral form of Eq.~\eqref{eq:stochastic_master} with respect to $\dot\phi_\mathrm{e}(s)$ and obtain
\begin{equation}
\frac{\delta\rho_\mathrm{I}(t)}{\delta\dot\phi_\mathrm{e}(t)}
=\mathrm{i}[\sigma_{22}+\sigma_{33},\rho_\mathrm{I}(t)].
\end{equation}

Substituting this result into Eq.~\eqref{eq:novikov_e} and applying the same procedure to the bridge-assisting laser phase noise, we obtain
\begin{equation}
\begin{aligned}
\left\langle\dot\phi_\mathrm{e}(t)\rho_\mathrm{I}(t)\right\rangle
&=\frac{\mathrm{i}\gamma_\mathrm{e}}{2}
[\sigma_{22}+\sigma_{33},\rho(t)],\\
\left\langle\dot\phi_\mathrm{b}(t)\rho_\mathrm{I}(t)\right\rangle
&=\frac{\mathrm{i}\gamma_\mathrm{b}}{2}
[\sigma_{33},\rho(t)].
\end{aligned}
\end{equation}
The resulting ensemble-averaged quantum master equation takes the form
\begin{equation}
\dot\rho=-\mathrm{i}[H(t),\rho]+\gamma_\mathrm{e}\mathcal D[\sigma_{22}+\sigma_{33}]\rho
+\gamma_\mathrm{b}\mathcal D[\sigma_{33}]\rho+\mathcal L\rho.
\label{eq:master_eq}
\end{equation}

\section{Isomeric population bound based on the quantum master equation}
\label{app:exact_bound}
Equation~\eqref{eq:master_eq} yields the following equations of motion for the density-matrix elements:

\begin{equation}
\begin{aligned}
\dot\rho_{21}
&=-\left[\frac{\gamma_\mathrm{e}+\kappa_{\mathrm{tot}}}{2}+\mathrm{i}\delta_\mathrm{e}\right]\rho_{21}
-\mathrm{i}\Omega_\mathrm{e}(\rho_{11}-\rho_{22})-\mathrm{i}\Omega_\mathrm{b}^*\rho_{31},\\
\dot\rho_{31}
&=-\left[\frac{\gamma_\mathrm{e}+\gamma_\mathrm{b}}{2}+\mathrm{i}(\delta_\mathrm{e}+\delta_\mathrm{b})\right]\rho_{31}
+\mathrm{i}\Omega_\mathrm{e}\rho_{32}-\mathrm{i}\Omega_\mathrm{b}\rho_{21},\\
\dot\rho_{32}
&=-\left[\frac{\gamma_\mathrm{b}+\kappa_{\mathrm{tot}}}{2}+\mathrm{i}\delta_\mathrm{b}\right]\rho_{32}
+\mathrm{i}\Omega_\mathrm{e}^*\rho_{31}-\mathrm{i}\Omega_\mathrm{b}(\rho_{22}-\rho_{33}),\\
\dot\rho_{11}
&=-2\operatorname{Im}(\Omega_\mathrm{e}\rho_{21}^*)+\kappa_{21}\rho_{22},\\
\dot\rho_{22}
&=2\operatorname{Im}(\Omega_\mathrm{e}\rho_{21}^*)-2\operatorname{Im}(\Omega_\mathrm{b}\rho_{32}^*)
-\kappa_{\mathrm{tot}}\rho_{22},\\
\dot\rho_{33}
&=2\operatorname{Im}(\Omega_\mathrm{b}\rho_{32}^*),\\
\dot\rho_{44}&=\kappa_{24}\rho_{22},
\end{aligned}
\label{eq:s_bound_elements}
\end{equation}
where $\rho_{ij}=\langle i|\rho|j\rangle$ and
$\kappa_{\rm tot}=\kappa_{21}+\kappa_{24}$ is the total spontaneous decay rate of the state $|2\rangle$. To establish an upper bound on the isomeric population $\rho_{33}(t)$, we construct the following nonnegative function involving $\rho_{33}(t)$ and its associated coherences:
\begin{equation}
Q(t)=\frac12\rho_{33}(t)^2+|\rho_{31}(t)|^2+|\rho_{32}(t)|^2.
\label{eq:s_Q}
\end{equation}

Using the identity
\begin{equation}
	\frac{\mathrm{d}}{\mathrm{d}t}|z(t)|^2
	=2\operatorname{Re}[z^*(t)\dot z(t)],
\end{equation}
we differentiate Eq.~\eqref{eq:s_Q} to obtain
\begin{equation}
	\dot Q
	=\rho_{33}\dot\rho_{33}
	+2\operatorname{Re}\!\left(
	\rho_{31}^*\dot\rho_{31}
	+\rho_{32}^*\dot\rho_{32}
	\right).
\end{equation}
Substituting the equations of motion in Eq.~\eqref{eq:s_bound_elements}, we find that all terms involving $\Omega_\mathrm{e}$ cancel exactly, yielding
\begin{equation}
\begin{aligned}
\dot Q
&=-(\gamma_\mathrm{e}+\gamma_\mathrm{b})|\rho_{31}|^2-(\gamma_\mathrm{b}+\kappa_{\mathrm{tot}})|\rho_{32}|^2+2\operatorname{Im}\!\left[\Omega_\mathrm{b}
(\rho_{31}^*\rho_{21}+\rho_{22}\rho_{32}^*)\right].
\end{aligned}
\label{eq:s_Q_identity}
\end{equation}

Applying the Cauchy-Schwarz inequality to the last term in Eq.~\eqref{eq:s_Q_identity}, we obtain
\begin{equation}
	\begin{aligned}
		\dot Q
		\le{}&-(\gamma_\mathrm{e}+\gamma_\mathrm{b})|\rho_{31}|^2
		-(\gamma_\mathrm{b}+\kappa_{\mathrm{tot}})|\rho_{32}|^2+2|\Omega_\mathrm{b}|
		\sqrt{(|\rho_{31}|^2+|\rho_{32}|^2)
			(|\rho_{21}|^2+\rho_{22}^2)}.
	\end{aligned}
\end{equation}
To bound both damping terms, we define $\gamma_\mathrm{m}=\min\{\gamma_\mathrm{e}+\gamma_\mathrm{b},\gamma_\mathrm{b}+\kappa_{\mathrm{tot}}\}>0$, yielding
\begin{equation}
	\dot Q
\le{}-\gamma_\mathrm{m}(|\rho_{31}|^2+|\rho_{32}|^2)+2|\Omega_\mathrm{b}|
\sqrt{|\rho_{31}|^2+|\rho_{32}|^2}\sqrt{|\rho_{21}|^2+\rho_{22}^2}.
	\label{eq}
\end{equation}
Completing the square on the right-hand side of the above equation, we obtain
\begin{equation}
	\begin{aligned}
		\dot Q
		&\le\frac{|\Omega_\mathrm{b}|^2}{\gamma_\mathrm{m}}\left(|\rho_{21}|^2+\rho_{22}^2\right)\le\frac{\Omega_\mathrm{b,m}^2}{\gamma_\mathrm{m}}\rho_{22}(1-\rho_{44}),
	\end{aligned}
	\label{eq:s_Q_estimate}
\end{equation}
where $\Omega_\mathrm{b,m}=\max_{t_0\le s\le T}|\Omega_\mathrm{b}(s)|$ denotes the peak bridge Rabi frequency on the fixed interval $[t_0,T]$. The second inequality follows from $|\Omega_\mathrm{b}|\le\Omega_\mathrm{b,m}$, the positivity of the density matrix, $|\rho_{21}|^2\le\rho_{11}\rho_{22}$, and population conservation.

For $\kappa_{24}>0$, using $\dot\rho_{44}=\kappa_{24}\rho_{22}$ in Eq.~\eqref{eq:s_Q_estimate} and defining $C=\Omega_\mathrm{b,m}^2/(\gamma_\mathrm{m}\kappa_{24})$, we obtain
\begin{equation}
\frac{\mathrm{d}}{\mathrm{d}t}\left[Q+\frac C2(1-\rho_{44})^2\right]\le0.
\label{eq:s_monotone_Q}
\end{equation}
Since $Q(t_0)=\rho_{44}(t_0)=0$, integrating the above inequality from $t_0$ to $t$ yields
\begin{equation}
Q(t)+\frac C2[1-\rho_{44}(t)]^2\le\frac C2.
\label{eq:s_integrated_Q}
\end{equation}

Using $Q(t)\ge\rho_{33}^2(t)/2$, Eq.~\eqref{eq:s_integrated_Q} yields
\begin{equation}
	\rho_{33}^2(t)+C[1-\rho_{44}(t)]^2\le C,
	\label{eq:s_rho33}
\end{equation}
which reproduces the inequality used in the main text. Population conservation also implies $1-\rho_{44}\ge\rho_{33}$, so Eq.~\eqref{eq:s_rho33} gives
\begin{equation}
\rho_{33}(t)\le\sqrt{\frac{C}{1+C}}
=\frac{\Omega_\mathrm{b,m}}{\sqrt{\Omega_\mathrm{b,m}^2+\gamma_\mathrm{m}\kappa_{24}}},
\qquad t_0\le t\le T.
\label{eq:s_exact_bound}
\end{equation}
This bound holds for arbitrary electronic driving and detunings, including time-dependent detunings, provided that the bridge coupling remains bounded by $\Omega_\mathrm{b,m}$ over the considered interval. In particular, if $\gamma_\mathrm{m}\kappa_{24}>399\Omega_\mathrm{b,m}^2$, the isomeric population necessarily remains below $5\%$ throughout this interval. 

\section{Derivation of the rate equation and proof of the isomeric population bound in Eq. (5) of the main text}
\label{app:rate}

\subsection{Derivation of the rate equation}

We consider the quantum master equation in Eq.~\eqref{eq:s_bound_elements} in the broad-linewidth regime, where
\begin{equation}
\gamma_\mathrm{e}, \gamma_\mathrm{b}
\gg |\Omega_\mathrm{e}(t)|,\ |\Omega_\mathrm{b}(t)|.
\end{equation}
In this regime, the coherences relax much faster than the populations evolve. Therefore, we adiabatically eliminate the coherences by setting $\dot\rho_{12}\simeq\dot\rho_{23}\simeq0$ and neglecting the second-order coherence $\rho_{13}$. This yields
\begin{equation}
\begin{aligned}
\rho_{12}
&\simeq
\frac{2\mathrm{i}\Omega_\mathrm{e}^*(t)}{\gamma_\mathrm{e}+\kappa_\mathrm{tot}-2\mathrm{i}\delta_\mathrm{e}}
(\rho_{11}-\rho_{22}),\\
\rho_{23}
&\simeq
\frac{2\mathrm{i}\Omega_\mathrm{b}^*(t)}{\gamma_\mathrm{b}+\kappa_\mathrm{tot}-2\mathrm{i}\delta_\mathrm{b}}
(\rho_{22}-\rho_{33}),\\
\rho_{13}
&\simeq0.
\end{aligned}
\label{eq:s_detuned_coherences}
\end{equation}

Substituting Eq.~\eqref{eq:s_detuned_coherences} into the population equations in Eq.~\eqref{eq:s_bound_elements}, we obtain the following rate equation:
\begin{equation}
\begin{aligned}
\dot\rho_{11}
&=R_\mathrm{e}(t)(\rho_{22}-\rho_{11})
+\kappa_{21}\rho_{22},\\
\dot\rho_{22}
&=R_\mathrm{e}(t)(\rho_{11}-\rho_{22})
+R_\mathrm{b}(t)(\rho_{33}-\rho_{22})
-\kappa_\mathrm{tot}\rho_{22},\\
\dot\rho_{33}
&=R_\mathrm{b}(t)(\rho_{22}-\rho_{33}),\\
\dot\rho_{44}
&=\kappa_{24}\rho_{22},
\end{aligned}
\label{eq:rate-eq}
\end{equation}
with
\begin{equation}
R_\alpha(t)=
\frac{4|\Omega_\alpha(t)|^2(\gamma_\alpha+\kappa_{\rm tot})}
{(\gamma_\alpha+\kappa_{\rm tot})^2+4\delta_\alpha^2},
\qquad \alpha=\mathrm{e}, \mathrm{b}.
\label{eq:s_detuned_rates}
\end{equation}
Here, $R_\mathrm{e}(t)$ and $R_\mathrm{b}(t)$ denote the effective laser-induced transition rates between $|1\rangle$ and $|2\rangle$ and between $|2\rangle$ and $|3\rangle$, respectively.

\subsection{Isomeric population bound derived from the rate equation}
\label{app:population_bound}
Within the rate-equation description, the effective transition rates satisfy
\begin{equation}
	0\le R_\mathrm{e}(t)\le R_\mathrm{e,m},\qquad R_\mathrm{b}(t)\ge0,
		\label{eq:s_rate}  
\end{equation}
where $R_\mathrm{e,m}=\max_{t_0\le t\le T}R_\mathrm{e}(t)$. To establish an upper bound on the isomeric population for arbitrary time-dependent laser driving, we first prove the inequality
\begin{equation}
	\rho_{22}(t)\le
	\frac{R_\mathrm{e,m}}{2R_\mathrm{e,m}+\kappa_{\mathrm{tot}}}
	[1-\rho_{33}(t)].
	\label{eq:s_intermediate_bound}
\end{equation}
To this end, we define $\eta=1+\kappa_\mathrm{tot}/R_\mathrm{e,m}\ge1$ and introduce two auxiliary functions,
\begin{equation}
	\begin{aligned}
		g_1(t)&=(\eta+1)\rho_{22}(t)+\rho_{33}(t)-1,\\
		g_2(t)&=\rho_{33}(t)-\frac{1}{\eta+2}.
	\end{aligned}
	\label{eq:s_auxiliary_g}
\end{equation}
By definition, $g_1(t)\le0$ directly implies Eq.~\eqref{eq:s_intermediate_bound}. We therefore aim to show that both $g_1(t)$ and $g_2(t)$ remain nonpositive throughout the evolution. 

For the initial state $|1\rangle$, we have $g_1(t_0)=-1$ and $g_2(t_0)=-1/(\eta+2)$. To show that both functions remain nonpositive throughout the evolution, we introduce the nonnegative auxiliary function
\begin{equation}
	\mathcal E(t)
	=\frac12[g_1(t)]_+^2
	+\frac{\eta(\eta+2)}{2}[g_2(t)]_+^2,
	\qquad
	[x]_+=\max(x,0).
\end{equation}
By construction, $\mathcal E(t)=0$ if and only if $g_1(t)\le0$ and $g_2(t)\le0$. Since $\mathcal E(t_0)=0$, it suffices to prove that $\dot{\mathcal E}(t)\le0$ throughout the evolution.  Noting that $[x]_+^2/2$ is continuously differentiable and satisfies
\begin{equation}
	\frac{\dx}{\dx t}\frac{[x(t)]_+^2}{2}
	=[x(t)]_+\dot x(t),
\end{equation}
we obtain
\begin{equation}
	\dot{\mathcal E}(t)
	=[g_1(t)]_+\dot g_1(t)
	+\eta(\eta+2)[g_2(t)]_+\dot g_2(t).
	\label{eq:s_E_derivative}
\end{equation}
	
To evaluate $\dot{\mathcal E}(t)$, the derivatives of $g_1(t)$ and $g_2(t)$ can be expressed using the rate equation, population conservation, and $\kappa_\mathrm{tot}=R_\mathrm{e,m}(\eta-1)$ as
\begin{equation}
	\begin{aligned}
		\dot g_1={}&
		-\left[
		(\eta+1)R_\mathrm{e}(t)+\frac{\eta R_\mathrm{b}(t)}{\eta+1}
		\right]g_1
		+\frac{\eta(\eta+2)R_\mathrm{b}(t)}{\eta+1}g_2\\
		&-(\eta+1)\left[
		\kappa_\mathrm{tot}
		\left(1-\frac{R_\mathrm{e}(t)}{R_\mathrm{e,m}}\right)\rho_{22}
		+R_\mathrm{e}(t)\rho_{44}
		\right],\\
		\dot g_2={}&
		\frac{R_\mathrm{b}(t)}{\eta+1}g_1
		-\frac{(\eta+2)R_\mathrm{b}(t)}{\eta+1}g_2.
	\label{eq:g_derivative}
	\end{aligned}
\end{equation}
Substituting Eq.~\eqref{eq:g_derivative} into Eq.~\eqref{eq:s_E_derivative} and using $[g]_+g=[g]_+^2$ together with the inequalities $[g_1]_+g_2\le[g_1]_+[g_2]_+$ and $[g_2]_+g_1\le[g_1]_+[g_2]_+$, we find that $\dot{\mathcal E}(t)$ satisfies
\begin{equation}
	\begin{aligned}
		\dot{\mathcal E}(t)
		\le{}&
		-(\eta+1)R_\mathrm{e}(t)[g_1(t)]_+^2-\frac{\eta R_\mathrm{b}(t)}{\eta+1}
		\left([g_1(t)]_+-(\eta+2)[g_2(t)]_+\right)^2\\
		&-(\eta+1)\left[
		\kappa_\mathrm{tot}\left(1-\frac{R_\mathrm{e}(t)}{R_\mathrm{e,m}}\right)\rho_{22}(t)
		+R_\mathrm{e}(t)\rho_{44}(t)
		\right][g_1(t)]_+\\
		\le{}&0.
	\end{aligned}
	\label{eq:s_E_bound}
\end{equation}
The last inequality follows from Eq.~\eqref{eq:s_rate}. Since $\mathcal E(t_0)=0$ and $\mathcal E(t)\ge0$, it follows that $\mathcal E(t)=0$ throughout the evolution. Consequently, Eq.~\eqref{eq:s_intermediate_bound} is established.
	
We now turn to establishing the upper bound on the isomeric population $\rho_{33}(t)$. Substituting the upper bound on $\rho_{22}(t)$ from Eq.~\eqref{eq:s_intermediate_bound} into the equation of motion for $\rho_{33}(t)$ in Eq.~\eqref{eq:rate-eq} yields
\begin{equation}
	\dot\rho_{33}(t)
	+\frac{\eta+2}{\eta+1}R_\mathrm{b}(t)\rho_{33}(t)
	\le\frac{R_\mathrm{b}(t)}{\eta+1}.
 \label{eq:s_in_rho33}
\end{equation}
To solve this differential inequality, we introduce the integrating factor
\begin{equation}
	\mu(t)
	=\exp\!\left[
	\frac{\eta+2}{\eta+1}B(t)
	\right],
	\qquad
	B(t)=\int_{t_0}^tR_\mathrm{b}(u)\,\mathrm{d}u.
\end{equation}
Here, $B(t)$ is the dimensionless integrated bridge transition rate. Multiplying Eq.~\eqref{eq:s_in_rho33} by $\mu(t)$ and using $\dot\mu(t)=(\eta+2)\mu(t)R_\mathrm{b}(t)/(\eta+1)$, we obtain
\begin{equation}
	\frac{\dx}{\dx t}\bigl[\mu(t)\rho_{33}(t)\bigr]
	\le\frac{\mu(t)R_\mathrm{b}(t)}{\eta+1}
	=\frac{\dot\mu(t)}{\eta+2}.
\end{equation}
Integrating the above differential inequality from $t_0$ to $t$ and using $\rho_{33}(t_0)=0$ and $\mu(t_0)=1$, we obtain
\begin{equation}
\begin{aligned}
\rho_{33}(t)
&\le\frac{1-\mu(t)^{-1}}{\eta+2}=
\frac{R_\mathrm{e,m}}
{3R_\mathrm{e,m}+\kappa_\mathrm{tot}}
\left\{
1-\exp\!\left[
-\frac{3R_\mathrm{e,m}+\kappa_\mathrm{tot}}
{2R_\mathrm{e,m}+\kappa_\mathrm{tot}}
B(t)
\right]
\right\}.
\end{aligned}
\end{equation}
The prefactor $R_\mathrm{e,m}/(3R_\mathrm{e,m}+\kappa_\mathrm{tot})$ sets the upper limit on the isomeric population, while the integrated bridge transition rate $B(t)$ imposes an additional finite-time restriction. Since the prefactor never exceeds $1/3$, neither pulse shaping nor timing optimization can increase the isomeric population beyond this value within the rate-equation regime. Notably, the $1/3$ bound persists even in the absence of spontaneous decay.

\section{Electronic Level Structures and Relevant Parameters of $^{229}\mathrm{Th}^{2+}$, $^{229}\mathrm{Th}^{3+}$, and $^{229}\mathrm{Th}^{35+}$}
\label{app:atomic}

\begin{figure}[t!]
    \centering
    \includegraphics[width=0.96\linewidth]{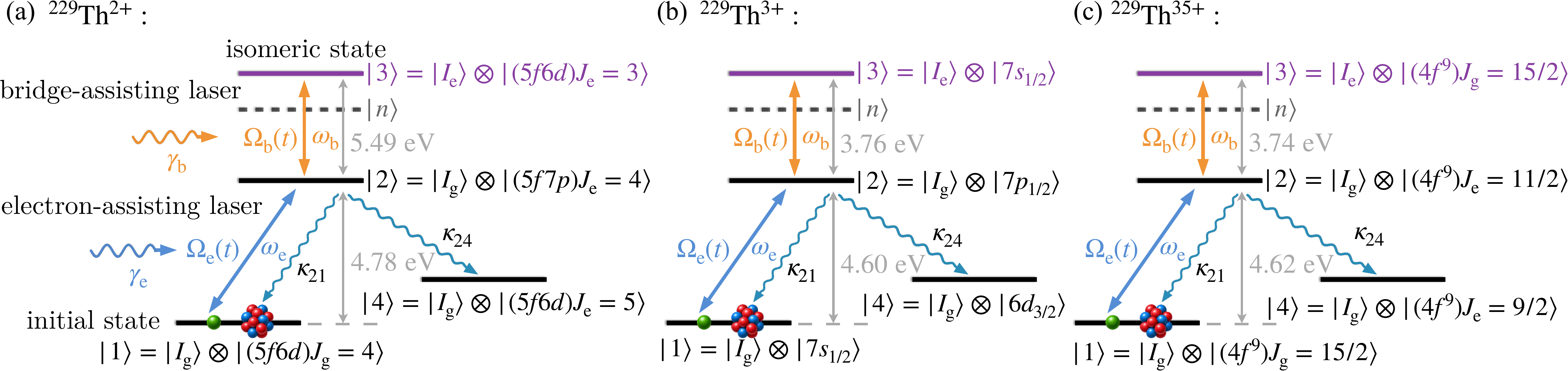}
    \caption{Electronic level schemes and decay channels for two-photon EB excitation in (a) $^{229}\mathrm{Th}^{2+}$, (b) $^{229}\mathrm{Th}^{3+}$, and (c) $^{229}\mathrm{Th}^{35+}$.}
    \label{fig:energy_level_structure}
\end{figure}

Figure~\ref{fig:energy_level_structure} illustrates the electronic level structures,
EB excitation pathways, and decay channels considered for $^{229}\mathrm{Th}^{2+}$, $^{229}\mathrm{Th}^{3+}$, and $^{229}\mathrm{Th}^{35+}$. The bare nuclear radiative decay rate is approximately $\Gamma_{\mathrm N}=4.13\times10^{-4}~\mathrm{s}^{-1}$ \cite{Tiedau2024}. For the EB channels considered here, the decay rates are enhanced by factors of approximately $10^4$ for $^{229}\mathrm{Th}^{2+}$ \cite{Dzuba2025} and $20$ for $^{229}\mathrm{Th}^{3+}$ \cite{Porsev2010a,Muller2017}, yielding $\Gamma_{\mathrm{EB}}=4.13~\mathrm{s}^{-1}$ and $8.30\times10^{-3}~\mathrm{s}^{-1}$, respectively. For $^{229}\mathrm{Th}^{35+}$, we calculate $\Gamma_{\mathrm{EB}}=5.93\times10^{-6}~\mathrm{s}^{-1}$ using the electronic matrix elements reported in Ref.~\cite{Porsev2021}. At a laser intensity of $5\times10^6~\mathrm{W/cm^2}$, Eq.~(6) of the main text gives the corresponding peak bridge Rabi frequencies $\Omega_{\mathrm{b},0}/2\pi$ of $6.00$, $0.475$, and $0.0127~\mathrm{MHz}$ for $^{229}\mathrm{Th}^{2+}$, $^{229}\mathrm{Th}^{3+}$, and $^{229}\mathrm{Th}^{35+}$, respectively.

The electronic decay rates $\kappa_{21}$ and $\kappa_{24}$ are determined from the lifetime and branching ratios of the intermediate state $|2\rangle$. For $^{229}\mathrm{Th}^{2+}$,  the electronic component $|(5f7p){J_\mathrm{e}=4}\rangle$ of $|2\rangle$ has a lifetime of approximately $2.7~\mathrm{ns}$~\cite{Safronova2014}, corresponding to $\kappa_{\mathrm{tot}}/2\pi=58.9~\mathrm{MHz}$. Its decay branches to several metastable levels, including $5f6d\,{}^3H_5$ and $5f6d\,{}^1G_4$, with branching fractions of $21\%$ and $10\%$, respectively~~\cite{Safronova2014}. The former lies at $4489.64~\mathrm{cm}^{-1}$ and has a lifetime of $0.741~\mathrm{s}$. We use this level to represent the effective loss state $|4\rangle$ and adopt a total leakage branching ratio of $\kappa_{24}/\kappa_{\mathrm{tot}}=30\%$, yielding $\kappa_{21}/2\pi=41.2~\mathrm{MHz}$ and $\kappa_{24}/2\pi=17.7~\mathrm{MHz}$. For $^{229}\mathrm{Th}^{3+}$, we adopt the decay rates $\kappa_{21}/2\pi=35~\mathrm{MHz}$ and $\kappa_{24}/2\pi=128~\mathrm{MHz}$ from Ref. \cite{Wang2024}. In contrast, our GRASP2018 calculations \cite{FroeseFischer2019} yield a much longer intermediate-state lifetime of approximately $50~\mathrm{s}$ for $^{229}\mathrm{Th}^{35+}$, corresponding to $\kappa_{21}/2\pi\approx3.2\times10^{-3}~\mathrm{Hz}$.  
The $|2\rangle \rightarrow |4\rangle$ decay channel connects the
$|(4f^9)J_\mathrm{e}=11/2\rangle$ and
$|(4f^9)J_\mathrm{e}=9/2\rangle$ electronic states.
Our calculations show that this transition is very weak,
allowing us to set $\kappa_{24}\approx 0$. For convenience, the electronic parameters for these three ions are summarized in Table~\ref{tab:transitions_B}.

We calculate the hyperfine splittings of $^{229}\mathrm{Th}^{35+}$ using
\begin{equation}
\Delta E 
	=\frac{A}{2}K
	+B\frac{3K(K+1)-4I(I+1)J(J+1)}
	{8I(2I-1)J(2J-1)},
\end{equation}
where $K=F(F+1)-I(I+1)-J(J+1)$, and $A$ and $B$ are the magnetic dipole and electric quadrupole hyperfine constants, respectively, calculated using GRASP2018. For the initial state, the nuclear spin is $I_\mathrm{g}=5/2$ and the electronic angular momentum is $J_\mathrm{e}=11/2$. The corresponding hyperfine constants are approximately $A_\mathrm{g}=0.70~\mathrm{GHz}$ and $B_\mathrm{g}=7.4~\mathrm{GHz}$. The allowed total angular momentum quantum numbers are $F_\mathrm{g}=3,4,5,6,7,8$, with hyperfine splittings of $-8.3,-7.7,-6.2,-2.9,2.6,11.4~\mathrm{GHz}$. For the final state with nuclear spin $I_\mathrm{e}=3/2$ and electronic angular momentum $J_\mathrm{g}=15/2$, the hyperfine constants are $A_\mathrm{e}=1.2~\mathrm{GHz}$ and $B_\mathrm{e}=29.4~\mathrm{GHz}$. The allowed values are $F_\mathrm{e}=6,7,8,9$, with corresponding hyperfine splittings of $-4.3,-13.7,-7.6,20.5~\mathrm{GHz}$.

\begin{table}[H]
    \centering
    \caption{Transition energies, Rabi frequencies, decay rates, and EB decay rates for the two-photon EB excitation schemes in $^{229}\mathrm{Th}^{2+}$, $^{229}\mathrm{Th}^{3+}$, and $^{229}\mathrm{Th}^{35+}$.}
    \label{tab:transitions_B}
    \setlength{\tabcolsep}{10pt} 
    \begin{tabular}{ccccccc}
        \hline\hline
     Ions   & {$\omega_{\text{e}}$ (eV)} 
        & {$\omega_{\text{b}}$ (eV)} 
        & {$\Omega_{\text{b,0}}/2\pi$ (MHz)} 
        & {$\kappa_{21}/2\pi$ (MHz)} 
        & {$\kappa_{24}/2\pi$ (MHz)}
        & {$\Gamma_{\mathrm{EB}}$ (s$^{-1}$)} \\
        \hline
        $^{229}\text{Th}^{2+}$  & 4.78 & 5.49 & 6.00        & 41.2        & 17.7        & 4.13 \\
        $^{229}\text{Th}^{3+}$  & 4.60 & 3.76 & $4.75 \times 10^{-1}$     & 35.0          & 128        & $8.30 \times 10^{-3}$  \\
        $^{229}\text{Th}^{35+}$ & 4.62 & 3.74 & $1.27 \times 10^{-2}$     & $3.20 \times 10^{-9}$      & 0        & $5.93 \times 10^{-6}$    \\
        \hline\hline
    \end{tabular}
\end{table}

\section{Comparison of the rate-equation and quantum master equation solutions}
\label{app:numerics}
\begin{figure}[t!]
    \centering
    \includegraphics[width=0.32\linewidth]{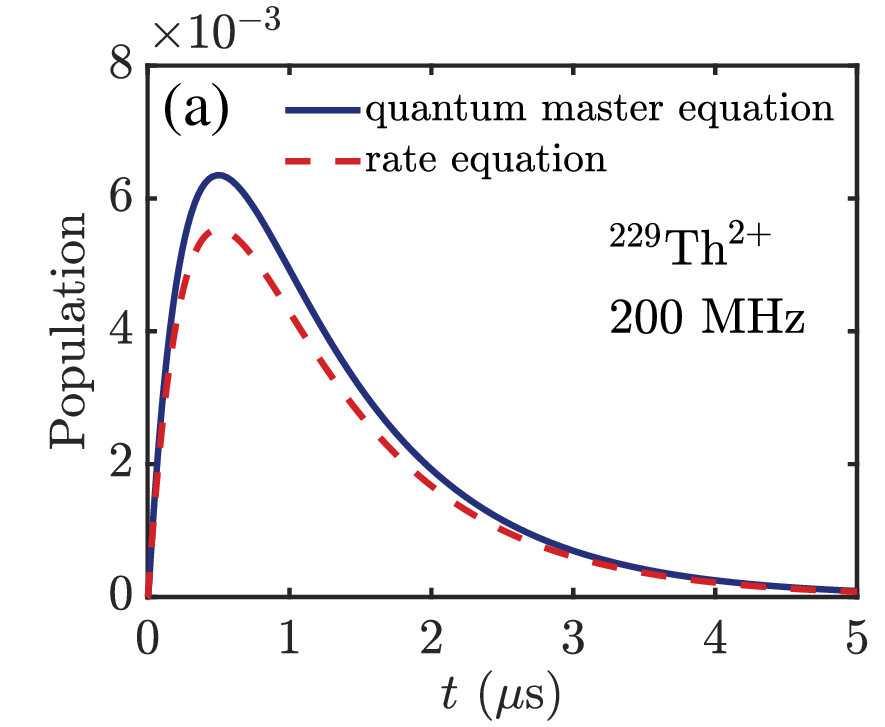}
    \includegraphics[width=0.32\linewidth]{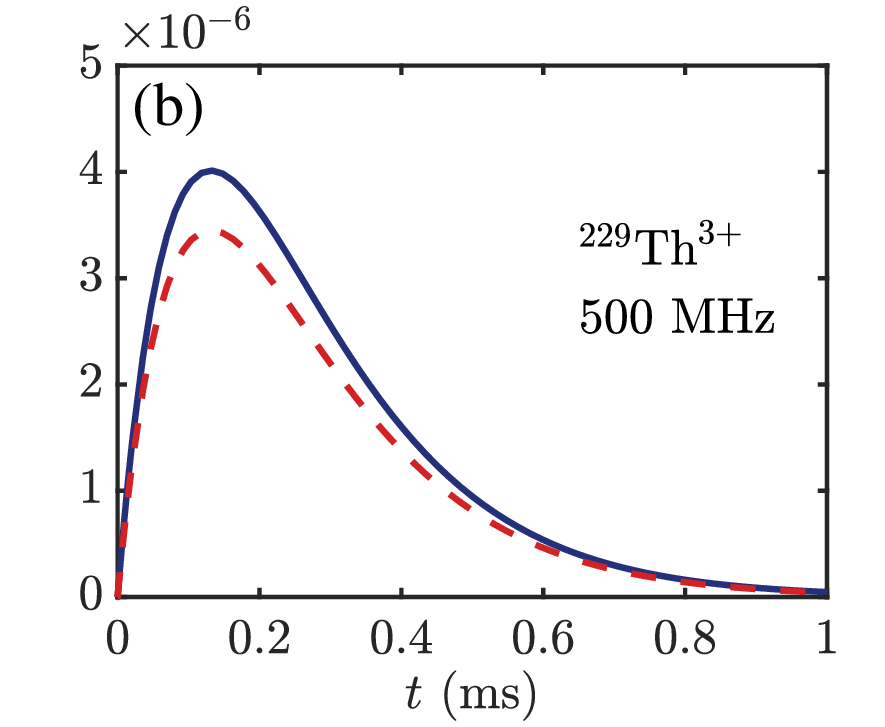}\hspace{-0.7em}
    \includegraphics[width=0.32\linewidth]{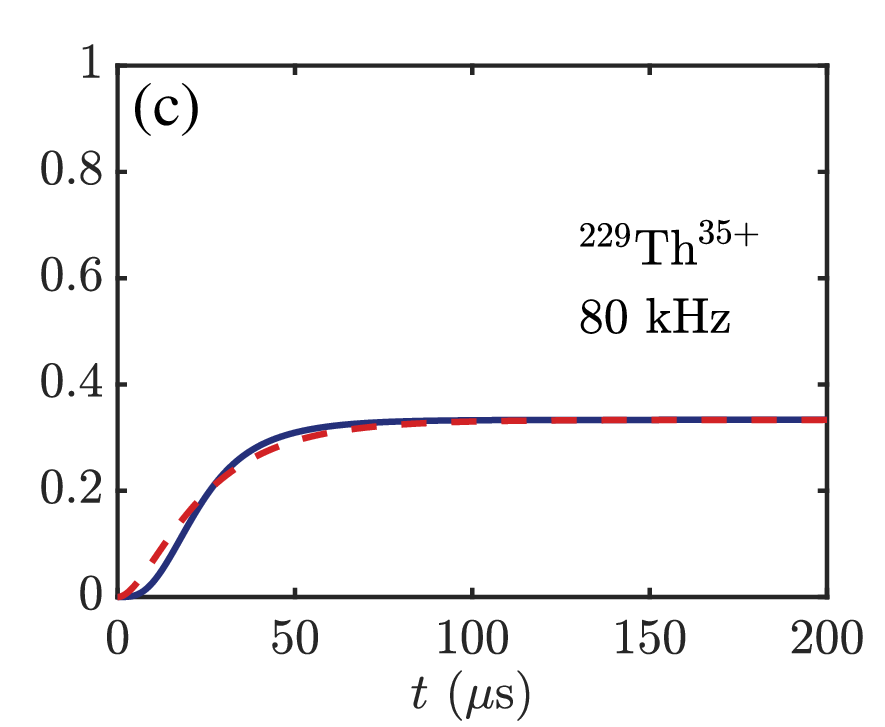}\vspace{-0.3em}
    \includegraphics[width=0.32\linewidth]{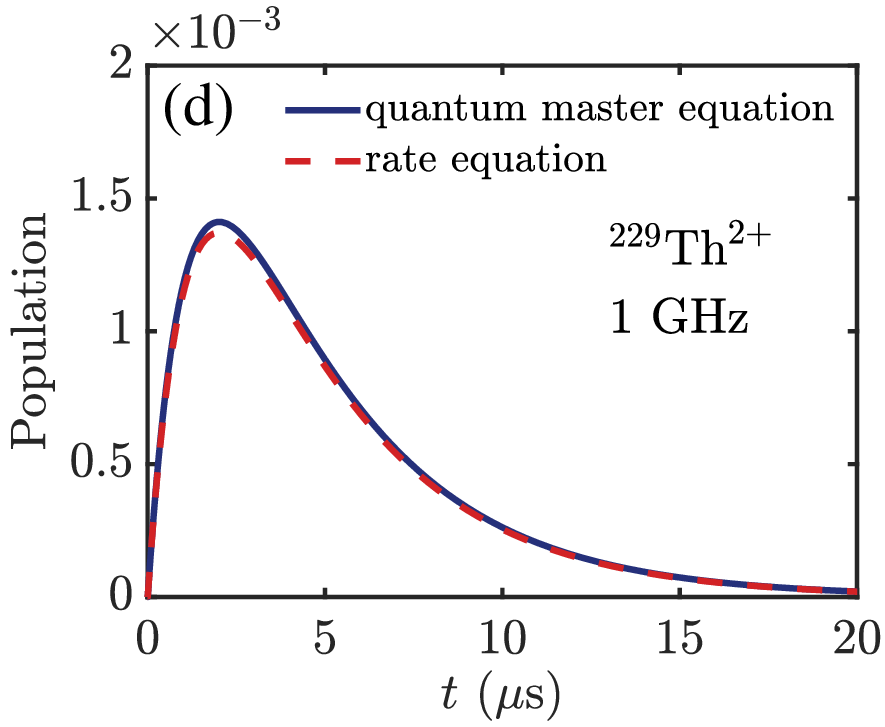}
    \includegraphics[width=0.32\linewidth]{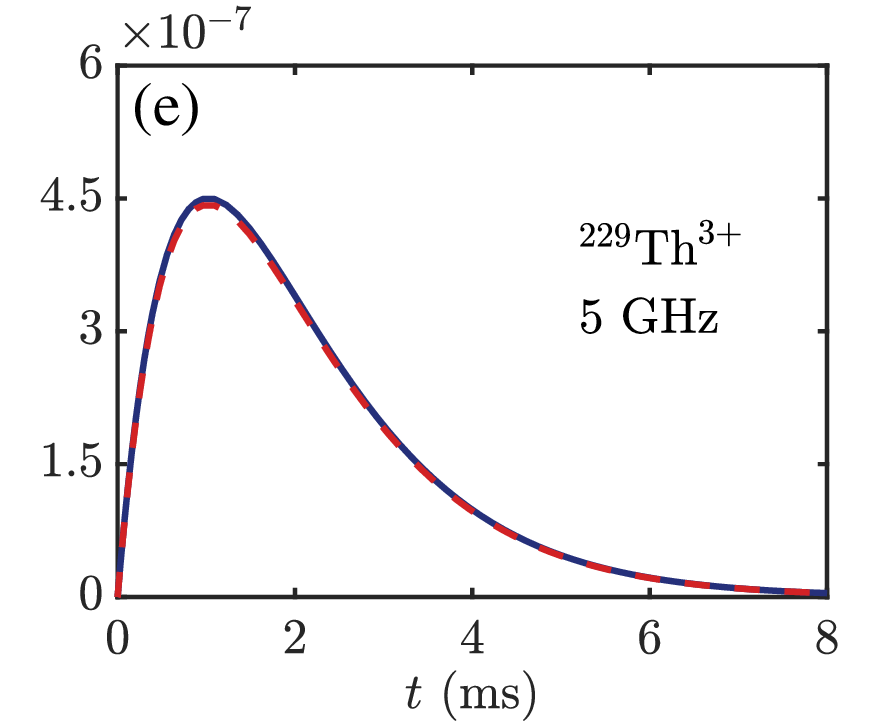}\hspace{-0.7em}
    \includegraphics[width=0.32\linewidth]{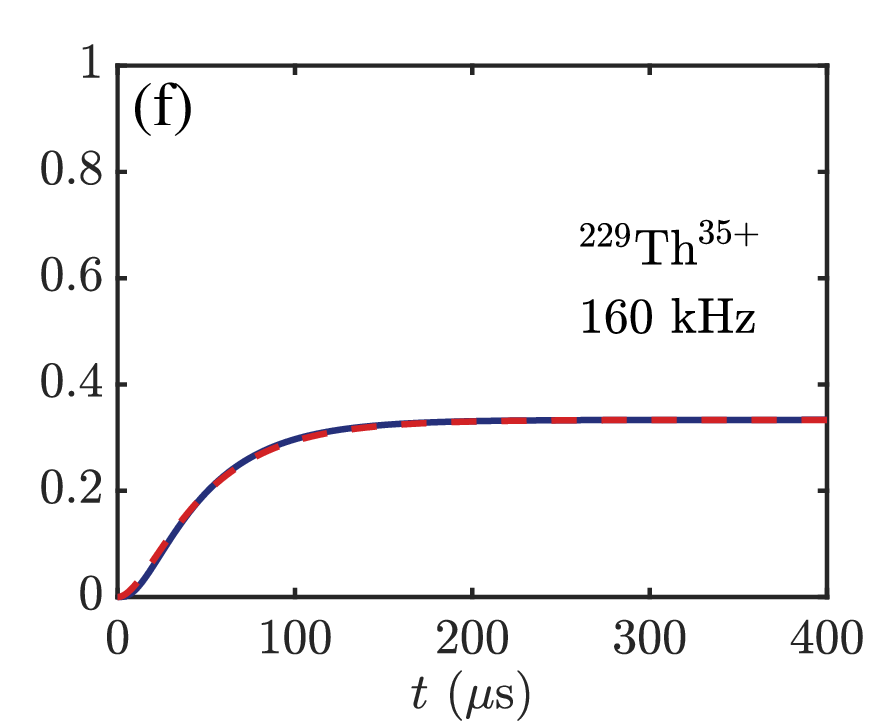}
    \caption{Comparison of the isomeric population $\rho_{33}(t)$ obtained from the rate equation and the quantum master equation for $^{229}\mathrm{Th}^{2+}$, $^{229}\mathrm{Th}^{3+}$, and $^{229}\mathrm{Th}^{35+}$ under  CW laser excitation. The laser linewidths are $\gamma_\mathrm{e}/2\pi=\gamma_\mathrm{b}/2\pi=200~\mathrm{MHz}$, $500~\mathrm{MHz}$, and $80~\mathrm{kHz}$ in panels (a–c), respectively, and $1~\mathrm{GHz}$, $5~\mathrm{GHz}$, and $160~\mathrm{kHz}$ in panels (d–f), respectively.}
    \label{fig:CW_rate_equation}
\end{figure}

We assess the validity of the rate-equation approximation for CW laser excitation by comparing the isomeric populations obtained from the rate equation in Eq.~\eqref{eq:rate-eq} with those obtained by solving the quantum master equation in Eq.~\eqref{eq:master_eq} for $^{229}\mathrm{Th}^{2+}$, $^{229}\mathrm{Th}^{3+}$, and $^{229}\mathrm{Th}^{35+}$. We use the parameters listed in Table~\ref{tab:transitions_B}, assuming $\Omega_\mathrm{e}=\Omega_\mathrm{b}$ and $\gamma_\mathrm{e}=\gamma_\mathrm{b}$ for simplicity. Figures~\ref{fig:CW_rate_equation}(a–c) show the comparisons at laser linewidths of $200~\mathrm{MHz}$, $500~\mathrm{MHz}$, and $80~\mathrm{kHz}$, respectively, while Figs.~\ref{fig:CW_rate_equation}(d–f) present the corresponding results at larger linewidths of $1~\mathrm{GHz}$, $5~\mathrm{GHz}$, and $160~\mathrm{kHz}$. The rate-equation results agree well with the quantum master equation solutions in both cases, with better agreement at larger linewidths. These comparisons confirm the validity of the rate-equation approximation in the broad-linewidth regime.

\putbib[refs]

\clearpage
\end{bibunit}
\end{document}